\documentclass[conference,letterpaper,10pt]{IEEEtran}
\IEEEoverridecommandlockouts
\usepackage{cite}
\usepackage{amsmath,amssymb,amsfonts}
\usepackage{graphicx}
\usepackage{textcomp}
\usepackage[dvipsnames]{xcolor}
\usepackage{booktabs}
\usepackage{multirow}
\usepackage{array}
\usepackage{mdframed}
\usepackage{adjustbox}
\usepackage{listings}
\usepackage{enumitem}
\usepackage{fontawesome5}
\usepackage{subcaption}

\usepackage{tikz}
\usetikzlibrary{arrows.meta, shapes}
\usetikzlibrary {shadows}
\usetikzlibrary{fit, backgrounds, calc, positioning, tikzmark}
\usetikzlibrary{fadings}
\usetikzlibrary{decorations.pathmorphing}
\usepackage{tcolorbox}

\usepackage[T1]{fontenc}

\usepackage{algorithm}
\usepackage{algorithmicx}
\usepackage[noend]{algpseudocode}

\usepackage{xurl}
\usepackage{hyperref}
\usepackage{cleveref}

\newcommand{\llbox}[1]{%
  \begin{tcolorbox}[
    width=\columnwidth,
    colback=black!6,
    colframe=black!6,
    boxrule=0pt,
    arc=2pt,
    top=1.5mm, bottom=1.5mm, left=2mm, right=1.5mm
  ]
  #1
  \end{tcolorbox}%
}

\usetikzlibrary{arrows.meta,patterns}

\definecolor{ovA}{HTML}{0072B2}   
\definecolor{ovB}{HTML}{E69F00}   
\definecolor{ovC}{HTML}{CC79A7}   
\definecolor{ovOn}{HTML}{009E73}  
\definecolor{ovNo}{HTML}{D55E00}  
\definecolor{ovInk}{HTML}{222222}

\tikzset{
  ovbox/.style   = {draw=ovInk, thick, rounded corners=2pt, fill=white, minimum width=2.6cm},
  ovactor/.style = {draw=ovInk, thick, rounded corners=3pt, fill=black!6,
                    minimum width=1.9cm, minimum height=0.6cm,
                    font=\footnotesize\bfseries, text=ovInk},
  ovfwd/.style   = {-{Latex[length=2.2mm]}, thick, draw=ovInk},
  ovlab/.style   = {font=\footnotesize, text=ovInk},
  ovmap/.style   = {-{Latex[length=2.6mm]}, line width=1.5pt, draw=ovOn},
  ovnomap/.style = {-{Latex[length=2.6mm]}, line width=1.5pt, draw=ovNo,
                    dash pattern=on 3pt off 2.5pt},
}

\newcommand{\ovbarfill}[5]{\fill[#5,rounded corners=1pt] (#1,#2) rectangle ({#1+#3},{#2+#4});}
\newcommand{\ovbarhatch}[5]{\path[pattern=north east lines,pattern color=#5,draw=#5,
  line width=0.4pt,rounded corners=1pt] (#1,#2) rectangle ({#1+#3},{#2+#4});}

\newcommand{\ovpromptbars}{%
  \ovbarfill{-1.05}{0.20}{1.6}{0.14}{ovA}%
  \ovbarfill{-1.05}{-0.07}{1.9}{0.14}{ovB}%
  \ovbarfill{-1.05}{-0.34}{1.3}{0.14}{ovC}}

\newcommand{\ovcodebars}{%
  \ovbarfill{-1.05}{0.36}{1.4}{0.12}{black!32}%
  \ovbarfill{-0.80}{0.08}{1.3}{0.12}{black!32}%
  \ovbarfill{-0.80}{-0.20}{1.0}{0.12}{black!32}%
  \ovbarfill{-1.05}{-0.48}{0.85}{0.12}{black!32}}

\newcommand{\ovcodetags}{%
  \ovbarfill{0.92}{0.355}{0.13}{0.13}{ovA}%
  \ovbarfill{0.92}{0.075}{0.13}{0.13}{ovB}%
  \ovbarfill{0.92}{-0.205}{0.13}{0.13}{ovB}%
  \ovbarfill{0.92}{-0.485}{0.13}{0.13}{ovC}}

\newcommand{\ovbinrows}{%
  \ovbarhatch{-1.05}{0.36}{1.7}{0.12}{ovA}%
  \ovbarhatch{-1.05}{0.08}{1.9}{0.12}{ovB}%
  \ovbarhatch{-1.05}{-0.20}{1.5}{0.12}{ovB}%
  \ovbarhatch{-1.05}{-0.48}{2.0}{0.12}{ovC}}

\algrenewcommand\algorithmiccomment[2][\itshape]{{#1\hfill\(\triangleright\)
    #2}}
\algrenewcommand{\algorithmicrequire}{\textbf{Input:}}
\algrenewcommand{\algorithmicensure}{\textbf{Output:}}

\newmdenv[
  backgroundcolor=gray!10,
  linecolor=black,
  linewidth=1pt,
  roundcorner=4pt,
  innertopmargin=6pt,
  innerbottommargin=8pt,
  innerleftmargin=8pt,
  innerrightmargin=8pt,
  skipabove=12pt,        
  skipbelow=12pt,        
  frametitlebackgroundcolor=black,
  frametitlefont=\bfseries\color{white},
  frametitlerule=false,
  frametitlealignment=\raggedright,
  frametitleaboveskip=6pt,
  frametitlebelowskip=6pt,
]{findingbox}

\newcommand{\inlineheadingbf}[1]{\medskip\noindent{\bfseries #1.}}
\newcommand{\inlineheadingit}[1]{\medskip\noindent{\it #1.}}

\def\BibTeX{{\rm B\kern-.05em{\sc i\kern-.025em b}\kern-.08em
    T\kern-.1667em\lower.7ex\hbox{E}\kern-.125emX}}
    
\makeatletter
\newcommand{\linebreakand}{%
  \end{@IEEEauthorhalign}
  \hfill\mbox{}\par
  \mbox{}\hfill
  \begin{@IEEEauthorhalign}
}
\makeatother

\begin{document}
\title{When LLMs Are the Compiler: Evaluating the Faithfulness of LLM-Generated Prompt Maps}

\author{
    \IEEEauthorblockN{Tobias Kiecker, Cedric Richter, and Lars Grunske}
    \IEEEauthorblockA{
        Humboldt-Universität zu Berlin\\
        Berlin, Germany\\
        \{tobias.kiecker, cedric.richter, lars.grunske\}@hu-berlin.de
    }
}

\maketitle

\begin{abstract}
Developers increasingly write and maintain natural-language descriptions of what
they want and accept the code an LLM generates, much as developers stopped
inspecting machine code once they trusted their compilers. In this scenario, the
prompt becomes the main artifact of development, and tests should be judged by what
they exercise of the prompt. Yet today, tests are often judged by how much of the
generated code they execute, not by which behavior of the prompt they exercise.
A traditional compiler preserves a map from source code to machine code, such as a
line table, which makes coverage computation and debugging possible. An LLM provides
no such map from the generated code back to the prompt. We thus study whether an LLM
can provide this map itself directly while it generates the code: a \emph{prompt map} from the generated code to the individual requirements in the prompt. 
With a prompt map, an ordinary test run can report which requirements the tests exercise. 
However, the value of such a map depends on whether it is faithful. 
We test this with mutation: we alter a requirement in the prompt and regenerate the code, and a test that detects the alteration should execute
the code that the map attributes to that requirement. Across three models and two
benchmarks, generating prompt maps does not significantly change pass@1, except for
one model on one benchmark, where it improves. 
Tests that detect an altered requirement execute its mapped code in 89--92\% of cases. 
Based on the maps, we find that coverage-guided testing increases prompt-level regression detection rates from 22.2\% to 32.6\% on HumanEval+ and from 16.7\% to 18.2\% on LiveCodeBench.
For fault localization, identifying the altered prompt location requires inspecting, on average, only 1.93 lines on HumanEval+ and 3.94 lines on LiveCodeBench.

\end{abstract}

\begin{IEEEkeywords}
LLM, code generation, faithfulness, testing 
\end{IEEEkeywords}

\section{Introduction}
Large language models (LLMs) can generate code from natural-language descriptions, which can significantly accelerate software development. 
This shifts how developers write, maintain, and test their software. Developers increasingly refine a description of what the software is intended to do and let the LLM regenerate or
update the code, instead of editing the code themselves.

This paradigm is often referred to as specification-driven development,
where the natural-language description becomes the main artifact of
development~\cite{piskala2026spec,monperrus2026bootstrapping,hassan2026towards}. The
argument for this view is based on the observation that generated code is cheap and can easily be regenerated~\cite{monperrus2026bootstrapping}.
Therefore, manual edits are often lost with the next regeneration, whereas the description
persists across regenerations and models. Additionally, as generation becomes faster,
the developer's attention becomes the scarce resource: reviewing every generated
line does not scale, while checking whether the description captures the intended
behavior does. AI-augmented development environments such as Kiro\footnote{\url{https://kiro.dev}} and
GitHub Spec Kit\footnote{\url{https://github.com/github/spec-kit}} have brought this into practice: in these frameworks, developers maintain
and review natural-language definitions of the intended behavior and leave the coding process
to the LLM.

This shift reintroduces old challenges into the new development workflow. 
Developers still write tests and run them on the generated code, but the artifact they maintain is the description. 
How do we know which parts of the description a test suite exercises, and thus whether the description is adequately tested? 
And when a test fails, which part of the description should the developer revise? These questions are challenging  for natural-language descriptions.

In traditional software engineering, these questions have established answers. When a compiler
translates source code to machine code, it can record how the output relates to the
source, for example in a line table that is emitted with a debug flag
(Figure~\ref{fig:code-binary}). A test run executes the machine code, and the map turns the executed instructions
into the source lines that the developer wrote. Debuggers use the same map to show
where a failure occurs in the source. An LLM that ``compiles'' a description to code
provides no such map (Figure~\ref{fig:debug-off}).

In practice, code generation requires a similar translation relating the user-defined
requirements to the code that implements them. 
We therefore ask whether the LLM can record this relation while it generates the code, as a
\emph{prompt map} from the generated code to the individual requirements of the
description (Figure~\ref{fig:debug-on}). 
With a prompt map, a test run reports which requirements the tests exercise, and a failing test points to the requirements whose code it executes.
Like a compiler's debug flag, a \emph{debug instruction} prompts the LLM to 
report additional debug information. 
During code generation, the LLM relates program statements to requirements, from which we construct the prompt map. 
In this paper, we present the first empirical study of these maps. 
Our analysis includes three models (GPT-6 Luna, Claude Sonnet 5.5, and Qwen3.8-27B) and two benchmarks (HumanEval+ and LiveCodeBench) and addresses the following three research questions:

\begin{figure*}[!t]
  \centering
  \begin{subfigure}[t]{0.31\textwidth}
    \centering
    \begin{tikzpicture}
  \useasboundingbox (-3.0,0.85) rectangle (1.5,-4.95);

  \node[ovbox, minimum height=1.0cm] (src) at (0,-0.7) {};
  \begin{scope}[shift={(0,-0.7)}] \ovpromptbars \end{scope}
  \node[ovlab, anchor=south] at ([yshift=1pt]src.north) {source program (e.g., Python)};

  \node[ovactor] (comp) at (0,-2.65) {Compiler};
  \draw[ovfwd] (src.south) -- (comp.north);

  \node[ovbox, minimum height=1.2cm] (out) at (0,-3.95) {};
  \begin{scope}[shift={(0,-3.95)}] \ovbinrows \end{scope}
  \node[ovlab, anchor=north] at ([yshift=-1pt]out.south) {binary};
  \draw[ovfwd] (comp.south) -- (out.north);

  \draw[ovmap] (out.west) .. controls (-2.65,-3.95) and (-2.65,-0.7) .. (src.west);
  \node[ovlab, text=ovOn, rotate=90] at (-2.75,-2.325) {\bfseries source map};
\end{tikzpicture}
    \caption{Traditional Compiler}
    \label{fig:code-binary}
  \end{subfigure}\hfill
  \begin{subfigure}[t]{0.31\textwidth}
    \centering
    \begin{tikzpicture}
  \useasboundingbox (-3.0,0.85) rectangle (1.5,-4.95);

  \draw[rounded corners=3pt, draw=black!45, fill=black!4] (-1.5,0.42) rectangle (1.3,0.78);
  \draw[rounded corners=2pt, draw=black!55, fill=black!18] (-1.35,0.48) rectangle (-0.89,0.72);
  \fill[black!60] (-1.24,0.6) circle (0.08);
  \node[ovlab, anchor=west] at (-0.8,0.6) {debug mode: \textbf{off}};

  \node[ovbox, minimum height=1.0cm] (src) at (0,-0.7) {};
  \begin{scope}[shift={(0,-0.7)}] \ovpromptbars \end{scope}
  \node[ovlab, anchor=south] at ([yshift=1pt]src.north) {prompt};

  \node[ovactor] (llm) at (0,-2.65) {LLM};
  \draw[ovfwd] (src.south) -- (llm.north);

  \node[ovbox, minimum height=1.2cm] (out) at (0,-3.95) {};
  \begin{scope}[shift={(0,-3.95)}] \ovcodebars \end{scope}
  \node[ovlab, anchor=north] at ([yshift=-1pt]out.south) {program};
  \draw[ovfwd] (llm.south) -- (out.north);

  \draw[ovnomap] (out.west) .. controls (-2.65,-3.95) and (-2.65,-0.7) .. (src.west)
    node[pos=0.25, fill=white, inner sep=1pt, text=ovNo, font=\large\bfseries] {?}
    node[pos=0.50, fill=white, inner sep=1pt, text=ovNo, font=\large\bfseries] {?}
    node[pos=0.75, fill=white, inner sep=1pt, text=ovNo, font=\large\bfseries] {?};
\end{tikzpicture}
    \caption{Without Debug Instructions}
    \label{fig:debug-off}
  \end{subfigure}\hfill
  \begin{subfigure}[t]{0.31\textwidth}
    \centering
    \begin{tikzpicture}
  \useasboundingbox (-3.0,0.85) rectangle (1.5,-4.95);

  \draw[rounded corners=3pt, draw=ovOn, fill=ovOn!10] (-1.5,0.42) rectangle (1.3,0.78);
  \draw[rounded corners=2pt, draw=ovOn, fill=ovOn] (-1.35,0.48) rectangle (-0.89,0.72);
  \fill[white] (-1.0,0.6) circle (0.08);
  \node[ovlab, anchor=west] at (-0.8,0.6) {debug mode: \textbf{on}};

  \node[ovbox, minimum height=1.0cm] (src) at (0,-0.7) {};
  \begin{scope}[shift={(0,-0.7)}] \ovpromptbars \end{scope}
  \node[ovlab, anchor=south] at ([yshift=1pt]src.north) {prompt};
  \node[ovlab] at (0,-1.40) {\textbf{+}};
  \node[draw=ovOn, thick, rounded corners=2pt, fill=ovOn!12, font=\scriptsize, text=ovInk,
        minimum width=2.3cm, minimum height=0.34cm] (dbg) at (0,-1.78) {debug instruction};

  \node[ovactor, draw=ovOn, fill=ovOn!8] (llm) at (0,-2.65) {LLM};
  \draw[ovfwd] (dbg.south) -- (llm.north);

  \node[ovbox, draw=ovOn, minimum height=1.2cm] (out) at (0,-3.95) {};
  \begin{scope}[shift={(0,-3.95)}] \ovcodebars \ovcodetags \end{scope}
  \node[ovlab, anchor=north] at ([yshift=-1pt]out.south) {annotated program};
  \draw[ovfwd] (llm.south) -- (out.north);

  \draw[ovmap] (out.west) .. controls (-2.65,-3.95) and (-2.65,-0.7) .. (src.west);
  \node[ovlab, text=ovOn, rotate=90] at (-2.75,-2.325) {\bfseries prompt map};
\end{tikzpicture}
    \caption{With Debug Instructions}
    \label{fig:debug-on}
  \end{subfigure}
  \caption{
  A traditional compiler (a) emits a map that relates binary instructions to
source lines. 
A regular LLM (b) provides none. 
We study whether an LLM, when instructed (c), can write a prompt map from the code a test executes to the requirements it exercises.}
  \label{fig:overview}
\end{figure*}
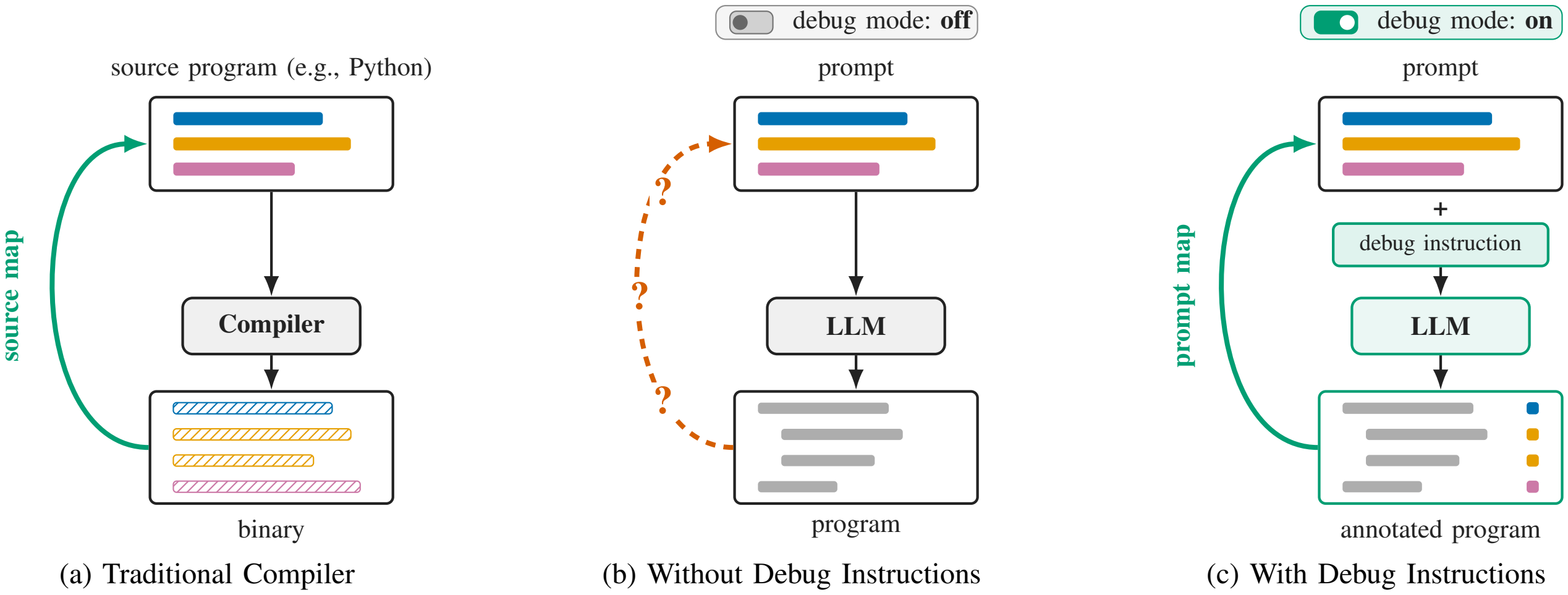

\medskip
\noindent\textbf{RQ1: Do debug instructions affect the correctness and cost of code
generation?} A prompt map is only useful if it describes the code the developer would
get anyway. Like a compiler's debug build, which is larger and slower than a release
build but behaves in the same way, we expect the footprint of generation to increase
and correctness to be preserved. We compare pass@1 and generated tokens with and
without the instruction. \emph{We do not find significant differences in pass@1, except
for Qwen3.8-27B on LiveCodeBench, where the instruction significantly improves it.
Median output-token increases by 15–211\%, depending on model and benchmark.}

\medskip
\noindent\textbf{RQ2: How faithful are the generated prompt maps?} Compilers do
not always produce faithful debug information~\cite{li2020debug,diluna2021debug2}.
An LLM-provided prompt map comes with no such guarantee either. Therefore, to test its faithfulness, we use a
basic observation of mutation testing~\cite{kim2027rethinking,hamidi2025intent}: a test that
detects the alteration of a single requirement should also exercise the code linked
to it. We alter a requirement, regenerate the code, and call a test that passes on
the original code but fails on the regenerated code \emph{detecting}. We measure how
often a detecting test executes the mapped code (link recall) and how many requirement links a detecting test confirms (link precision). 
Either outcome is informative: high faithfulness enables the design of coverage tools and debuggers over prompt maps, low faithfulness shows where an LLM's own account of its translation fails. 
\emph{We find that tests detecting altered requirements execute their mapped code in 88.79\% of cases on HumanEval+ and 92.31\% on LiveCodeBench, on average, while mutation testing confirms at least 85.16\% and 86.48\% of the mapped links, respectively.}

\medskip
\noindent\textbf{RQ3: How useful are the generated prompt maps?} A faithful prompt
map enables us to lift established software engineering methods to the prompt-level.
We investigate this with two applications that are made feasible by prompt maps: (1)
coverage-guided prompt-level regression testing and (2) prompt debugging. For (1), we use the
prompt map to identify requirements that are not yet exercised by the current test suite.
Then, we let an LLM generate new test cases guided by coverage gaps. For (2), we use the
prompt map to link failing tests back to faulty spans in the prompt. We investigate whether
this reduces the effort to spot prompt faults. 
\emph{Guiding testing towards coverage gaps increases regression detection rates from 22.2\% to 32.6\% on HumanEval+ and from 16.7\% to 18.2\% on LiveCodeBench. Prompt maps reduce the effort to spot prompt faults from around 7.47 to 1.93 lines on HumanEval+ and 8.09 to 3.94 lines on LiveCodeBench, requiring 6 and 4 fewer lines than a top-to-bottom inspection. We see this as an indication of the usefulness of prompt maps.}

\inlineheadingbf{Contributions} We present the first empirical study of prompt maps
generated during code generation. We show that requesting a prompt map largely preserves the
correctness of the generated code at the price of a larger output (RQ1), and we
introduce a mutation-based criterion to validate the faithfulness of the maps: a
test that detects the alteration of a requirement should also exercise the code
linked to it (RQ2). The criterion applies to any prompt map, however it is produced.

Beyond evaluating faithfulness, faithful prompt maps enable testing and debugging at the
level of the description (RQ3):
\begin{itemize}
    \item They relate tests to the requirements of the prompt, so developers can see
    which requirements their tests verify, and test generation can target the
    under-tested ones.
    \item They relate failing tests to potential prompt faults, so developers know
    which part of the description they might need to revise.
    \item They can expose requirements that the LLM did not implement: in our
    discussion, we observe that LLMs omit the link to a mutated requirement
    when they do not implement it.
\end{itemize}
In the future, prompt maps could supplement specification-driven development
environments, allowing them to report requirement coverage and debug information for
both generated and user-defined tests. Our criterion would serve to check and improve
the faithfulness of such maps.

\section{Related Work}

\inlineheadingbf{LLMs as Compilers}
Marcondes et al.~\cite{marcondes2023large} propose to view an LLM as a
compiler for natural language, with prompts as a new kind of programming
language. Liang et al.~\cite{liang2025prompts} interviewed 20 developers and
find that they treat prompts as programs but build mental models of the model
by interacting with it, not by reading code. Language systems build programs
around LLM calls: LMQL~\cite{beurer2023prompting} adds constraints and
control flow to prompts, DSPy~\cite{khattab2024dspy} compiles declarative
pipelines into optimized prompts, and MTP~\cite{dantanarayana2025mtp} lets
the runtime derive prompts from typed program constructs. Zhang et
al.~\cite{zhang2025exploring} study LLMs that compile C to assembly and
suggest that such compilers should embed debug information in their output,
without implementing or evaluating it. 
These works adopt the compiler view or build programs around LLMs. None of
them studies whether an LLM can supply debug information for natural-language
prompts, or whether the resulting map between code and prompt is faithful.

\inlineheadingbf{Prompt-Level Testing}
With natural language prompts becoming an increasingly important artifact of
development, there is growing interest in testing prompts automatically and
in understanding what the generated code does with respect to them.
PromptPex~\cite{sharma2025promptpex} extracts input and output specifications
from a prompt and generates tests that reveal regressions when the prompt
changes. Tambon et al.~\cite{tambon2026prompt} measure how well a test suite
exercises the behaviors described in a prompt, estimating coverage from LLM
attention without access to code. Hamidi et al.~\cite{hamidi2026effective}
find that statement coverage, branch coverage, and mutation testing on the
generated code detect few of the faults in LLM-generated programs. 
Abdullin et al.~\cite{abdullin2025testwars} compare LLM-based test generation with search-based testing and symbolic execution, finding higher mutation scores but lower fault-detection effectiveness for the LLM-based approach.
Mutation has also been applied to the prompt itself: Hamidi et
al.~\cite{hamidi2025intent} mutate the natural-language intent behind a
program and let an LLM synthesize mutants from the mutated intents, as a
complement to syntax-based mutation. Larbi et al.~\cite{larbi2026prompts} use mutation
to introduce underspecification into prompts. SpecMut~\cite{kim2027rethinking} applies mutation testing to the natural-language description instead of the code, evaluating tests against
mutants regenerated from mutated descriptions. 
We use mutants of the prompt in a similar way, but as a reference to validate the LLM-generated prompt map.
Beyond testing, traceability link recovery has also
been studied between requirements at different
abstraction levels, using LLMs~\cite{ge2025tracing},
and between code and natural-language descriptions,
using information retrieval~\cite{DBLP:journals/tse/AntoniolCCLM02},
deep learning~\cite{DBLP:conf/icse/0004CC17}, and LLMs~\cite{DBLP:conf/icse/Fuchbeta0KLETK25}.
These approaches relate prompts, code, and tests after the fact, from
outside the generation.
Velasco et al.~\cite{velasco2026automated} propose post-hoc links from AI-generated code to
training data, model internals and prompt components.
We study a different source of this relation: a
map that the LLM emits as part of the translation itself, as a compiler emits
debug information, and ask whether that map is faithful.

\inlineheadingbf{Faithfulness Testing}
When a source artifact is compiled to a target, developers need to be able to
relate what is produced to what was provided. Compilers establish this link with
debug information. Such an account is only
useful if it is \emph{faithful}, that is, if it reflects the translation that
actually took place. In machine learning, faithfulness is the property that an
explanation accurately reflects the reasoning behind a prediction, and
Jacovi and Goldberg~\cite{jacovi2020towards} argue that it should be graded and not binary.
Turpin et al.~\cite{turpin2023language} show that explanations produced by an
LLM can systematically misrepresent the true reason for its answer. This motivates
us to evaluate whether self-reported prompt maps are faithful.
Compilers face a similar problem: debug information and coverage tools relate the output back to the source and
are hard to test because their correct output is not known. Existing
approaches therefore rely on an independent source of truth. Li et
al.~\cite{li2020debug} and Di Luna et al.~\cite{diluna2021debug2} compare
the debugging behavior of optimized binaries with that of unoptimized ones,
Cod~\cite{yang2019automatic} requires that semantically equivalent variants of a
program produce the same coverage, Decov~\cite{yang2023heterogeneous} checks coverage
counts against debugger hit counts, and DebCovDiff~\cite{zhang2025debcovdiff}
compares the coverage tools of different compilers on real projects. Our criterion comes from mutation testing, where a 
test can kill a mutant only if it reaches the mutated code~\cite{ammann2008introduction,jia2010analysis,PapadakisK00TH19}.
We use mutants of the prompt as the reference against which we test the
faithfulness of LLM-generated prompt maps.
\section{Objectives and Research Questions}
\label{sec:rqs}

We study LLM-generated prompt maps that
relate code constructs to the user-defined requirements in the prompt. We ask whether obtaining such maps comes at a cost
to the generated code (RQ1), whether the maps are faithful (RQ2), and
whether they are useful (RQ3).

\begin{description}
  \item[\textbf{RQ1}:] \textbf{Do debug instructions affect the correctness
    and cost of the generated code?}
    Analogous to a traditional compiler, whose debug information should not
change the behavior of the compiled program, code generated with debug instructions
should be functionally equivalent to code generated without it. It may,
however, change the footprint of generation: the size of the code and the cost
of producing it.

  \item[\textbf{RQ2}:] \textbf{How faithful are generated prompt maps?}
    A faithful prompt map attributes the code that implements a behavior to
    that behavior. We test this with mutation: a test that detects a changed
    requirement should execute code the map attributes to it
    (Section~\ref{sec:mutation}).
  \item[\textbf{RQ3}:] \textbf{How useful are generated prompt maps?} We see two main applications
  where prompt maps become useful: (1) coverage-guided prompt testing and (2) prompt debugging.
  We thus evaluate whether coverage-guided regression testing of the prompt detects more regressions than an unguided variant
and whether the map narrows a failing test down to the changed requirement.
\end{description}

\section{Prompt Maps and Their Evaluation}

\subsection{Constructing Prompt Maps and Computing Coverage}

\definecolor{ovOn}{RGB}{25,132,67}
\definecolor{ovInk}{RGB}{32,38,43}
\definecolor{ovGray}{RGB}{120,128,138}
\tikzset{
  ovbox/.style={draw=ovInk!60,fill=white,line width=.48pt,rounded corners=2.5pt},
  ovlab/.style={font=\sffamily\bfseries\fontsize{8.6}{10}\selectfont,
    text=ovInk,inner sep=0pt},
  ovactor/.style={rounded corners=2pt,line width=.7pt,draw=ovOn,fill=ovOn!8,
    minimum width=1.60cm,minimum height=.42cm,
    font=\sffamily\bfseries\fontsize{8}{9}\selectfont,text=ovInk},
  ovactorTiny/.style={rounded corners=2pt,line width=.65pt,draw=ovGray,
    fill=ovGray!12,minimum width=.90cm,minimum height=.34cm,
    font=\sffamily\bfseries\fontsize{6.5}{7.2}\selectfont,text=ovInk},
  ovfwd/.style={draw=ovInk!75,line width=.65pt,
    -{Stealth[length=1.8mm,width=1.25mm]}},
  ovmap/.style={draw=ovOn,line width=.95pt,
    -{Stealth[length=1.9mm,width=1.35mm]}},
  ovtext/.style={anchor=west,inner sep=0pt,text=ovInk,
    font=\sffamily\fontsize{6.65}{8.15}\selectfont},
  ovcode/.style={anchor=west,inner sep=0pt,text=ovInk,
    font=\ttfamily\fontsize{4.8}{6.75}\selectfont},
  ovhit/.style={
    fill=ovOn!30,
    rounded corners=.9pt,
    inner xsep=1.3pt,
    inner ysep=.6pt
},
}

\begin{figure}[t]
\centering
\begin{tikzpicture}[x=1cm,y=1cm]
  \useasboundingbox (0,.70) rectangle (8.32,-6.83);


  \node[ovbox,fit={(1.05,-.02) (7.42,-1.39)},inner sep=0pt] (src) {};
  \node[ovtext] at (1.23,-.21)
    {\textit{``Given a list of numbers, return whether or not they}};
  \node[ovtext] at (1.23,-.45)
    {\textit{are sorted in ascending order.}};
  \node[ovtext,ovhit] (promptReqA) at (1.23,-.69)
    {\textit{If list has more than 1 duplicate of the same}};
  \node[ovtext,ovhit] (promptReqB) at (1.23,-.93)
    {\textit{number, return False.}};
  \node[ovtext] at (1.23,-1.18)
    {\textit{Assume no negative numbers and only integers.''}};

  \node[ovactorTiny] (llmsmall) at (.49,-1.61) {LLM};
  \draw[ovfwd,rounded corners=7pt]
    (src.west) -- (.49,-.70) -- (llmsmall.north);

  \node[font=\bfseries\fontsize{10.5}{11}\selectfont,text=ovInk]
    at (4.16,-1.65) {+};
  \node[ovbox,draw=ovOn,fill=ovOn!8,line width=.7pt,fit={(1.05,-1.91) (7.42,-3.08)},inner sep=0pt] (dbg) {};
  \node[ovtext] at (1.23,-2.11)
    {\textbf{ Req1:} Return True when the list is sorted in};
  \node[ovtext] at (1.23,-2.34)
    {ascending order, and False when it is not.};
  \node[ovtext,ovhit] (req2A) at (1.23,-2.57)
    {\textbf{Req2:} Return False if any number appears more};
  \node[ovtext,ovhit] (req2B) at (1.23,-2.80)
    {than twice in the list.};
  \draw[ovfwd,rounded corners=7pt]
    (llmsmall.south) -- (.49,-2.49) -- (dbg.west);

  \node[ovactor] (llm) at (4.17,-3.54) {LLM};
  \draw[ovfwd] (4.17,-3.09) -- (llm.north);
  \draw[ovfwd] (llm.south) -- (4.17,-3.97);

  \node[ovbox,fit={(1.05,-3.99) (7.42,-5.88)},inner sep=0pt] (out) {};
  \node[ovcode] at (1.23,-4.22)
    {\textcolor{blue!65!black}{def} is\_sorted(lst):};
  \node[ovcode,ovhit] (codeFor) at (1.49,-4.46)
    {\textcolor{blue!65!black}{for} i \textcolor{blue!65!black}{in} range(1, len(lst)):};
  \node[ovcode,ovhit] (codeIf1) at (1.75,-4.70)
    {\textcolor{blue!65!black}{if} lst[i] < lst[i - 1]:};
  \node[ovcode] at (2.01,-4.94)
    {\textcolor{blue!65!black}{return} False\ \ \textcolor{ovInk!50}{\# Req1}};
  \node[ovcode,ovhit] (codeIf2) at (1.75,-5.18)
    {\textcolor{blue!65!black}{if} i >= 2 \textcolor{blue!65!black}{and} lst[i] == lst[i - 1] == lst[i - 2]:};
  \node[ovcode,ovhit] (codeReq) at (2.01,-5.42)
    {\textcolor{blue!65!black}{return} False\ \ \# Req2};
  \node[ovcode] at (1.49,-5.66)
    {\textcolor{blue!65!black}{return} True\ \ \textcolor{ovInk!50}{\# Req1}};

  \draw[draw=ovInk!45,densely dashed,line width=.6pt]
    (1.07,-6.06) -- (7.40,-6.06);

  \node[ovbox,fit={(1.05,-6.23) (7.42,-6.72)},inner sep=0pt] (tests) {};
  \node[ovcode,ovhit] (testA) at (1.23,-6.47)
    {\qquad \qquad assert is\_sorted([1, 2, 2, 2, 3, 4]) == False \qquad \qquad};

  \draw[ovmap,rounded corners=19pt]
    (codeReq.east) -- (7.81,-5.42) -- (7.81,-2.80) -- (req2B.east);
  \draw[ovmap,rounded corners=21pt]
    (req2A.east) -- (8.02,-2.57) -- (8.02,-.69) -- (promptReqA.east);
\end{tikzpicture}
\caption{Example for \texttt{HumanEval/126}. The LLM is instructed to link each implemented
requirement. With a faithful prompt map, a test that exercises the behavior
``False if a number appears more than twice'' can be linked back to the prompt text
that defines it. }
\label{fig:humaneval126-debug-map}
\end{figure}
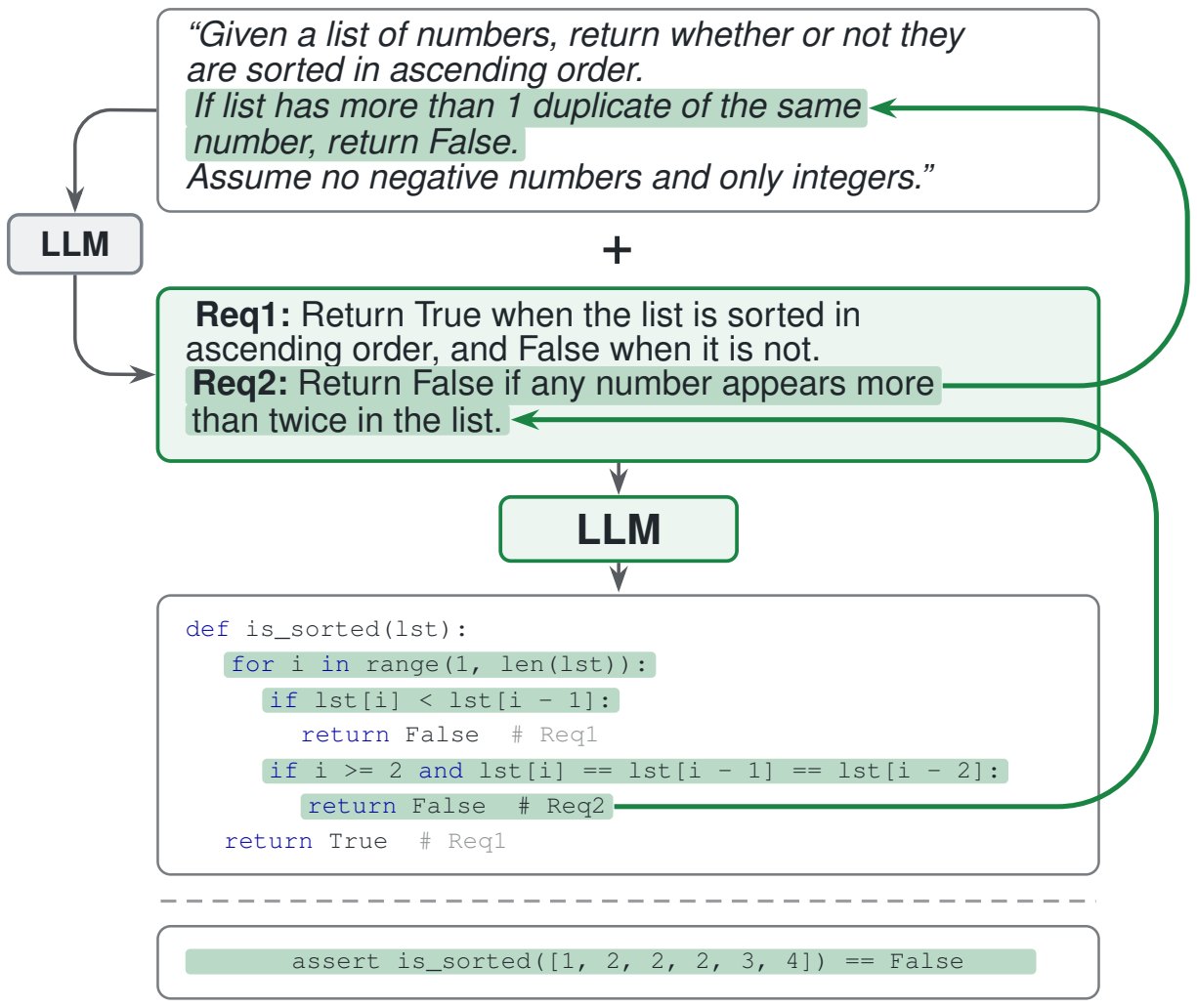

\noindent\textbf{Prompt Maps.}
A prompt $P$ describes the behavior of a target program. A decomposer LLM
$\mathcal{D}$ derives from $P$ a set of requirements,
$\mathcal{D}(P) = (\mathcal{R}, \sigma)$ with
$\mathcal{R} = \{R_1, \dots, R_n\}$. A requirement is not necessarily 
a syntactic span of $P$, but describes a concrete testable objective. 
We further define $\sigma$ which grounds each
requirement in the prompt, $\emptyset \neq \sigma(R_i) \subseteq \mathrm{spans}(P)$,
where a span is a character range of $P$. 

Now, let $L(C)$ be the executable lines of the
code $C$ generated from $P$. A \emph{prompt map} defines a relation
$M \subseteq L(C) \times \mathcal{R}$, where $(\ell, R_i) \in M$ states that line
$\ell$ implements $R_i$. 
We write $M(R_i) = \{\ell \mid (\ell, R_i) \in M\}$ for
the lines that map to $R_i$ and treat $M(R_i) = \emptyset$ as not implemented.
Composed with $\sigma$, $M$ relates each mapped line to the prompt spans it
implements. Figure~\ref{fig:humaneval126-debug-map} shows this for
\texttt{HumanEval/126}: the requirement $R_k$, ``False if a number appears more
than twice'', is grounded in the sentence of the prompt that defines it, and the
map links it to the lines that check for duplicates.

\inlineheadingbf{Code Generation with Debug Instructions}
In regular code generation, an LLM $\mathcal{G}$ maps a prompt to
code, $\mathcal{G}(P) = C$. In debug mode, we augment $P$ with a
\emph{debug instruction} that lists the requirements $\mathcal{R}$ with
identifiers and asks the LLM to annotate each line with the requirements it
implements: $\mathcal{G}_{\mathrm{debug}}(P, \mathcal{R}) = (C, M)$.  
We parse $M$ from the generated annotations.

\inlineheadingbf{Coverage Through Prompt Maps}\label{sec:coverage}
Let $\mathit{exec}(t) \subseteq L(C)$ be the lines executed by a test $t$.
A test $t$ \emph{covers} $R_i$ if it executes a line mapped to it,
\begin{equation}
  \mathit{covers}_{M}(t, R_i) \iff \mathit{exec}(t) \cap M(R_i) \neq \emptyset ,
\end{equation}
and the \emph{coverage} of a test suite $T$ is the share of requirements
covered by at least one of its tests:
\begin{equation}
  \mathit{Cov}(T) \;=\; \frac{\bigl|\{\, R_i \in \mathcal{R} \mid \exists\, t \in T :
  \mathit{covers}_{M}(t, R_i) \,\}\bigr|}{|\mathcal{R}|} 
\end{equation}

\inlineheadingbf{Impact on Code Generation}
Debug instructions should not come at the expense of the generated code. Ultimately,
we want the code generated with debug instructions, $\mathcal{G}_{debug}$, to be
functionally equivalent to code generated without it,
$\mathcal{G}$. We evaluate the change with a large reference test suite: the difference
in correctness should be bounded.
We expect the footprint of generation to grow: the decomposer adds an
LLM call, and the debug instruction and the annotations add input and output.

\subsection{Evaluating Faithfulness of Prompt Maps}\label{sec:mutation}
A prompt map is \emph{faithful} if it links each requirement to the code that
implements it, i.e., to the code whose behavior the requirement determines. This is
a behavioral property that we tie to test execution with a basic observation from
mutation testing~\cite{ammann2008introduction}:
\begin{center}
    \emph{Killability implies coverage.}
\end{center}
A test can only kill a mutant if it executes the mutated code, so it must
\emph{cover} the mutated line. We apply this observation to prompts. We alter
the part of a prompt that defines a requirement and regenerate the code. 
A test that passes on the original code but fails on the regenerated code detects
the alteration and must execute the code at which the two differ. We take this to be
the code that implements the requirement. A faithful prompt map links such code to
the requirement: the detecting test covers at least part of the code mapped to it.
A map for which this fails is unfaithful, i.e., the detecting test shows that code
implements part of the requirement, but the map does not link it.

\inlineheadingbf{Mutant Generation}
We mutate a requirement $R_i$ by asking an LLM for $k$ variants of $R_i$, each of
which changes the testable behavior of the requirement. The LLM may weaken, negate,
or perturb the requirement. Each mutated requirement $R'_m$ defines a mutant $m$ of
$R_i$; we write $\mathit{Mut}(R_i)$ for the mutants of $R_i$. A span rewriter LLM
rewrites $\sigma(R_i)$ so that the spans express $R'_m$ instead of $R_i$ and the
other requirements remain expressed, which yields the mutated prompt $P'_m$. We
generate the code
$(C'_m, M'_m) = \mathcal{G}_{\mathrm{debug}}(P'_m, \mathcal{R}'_m)$, where
$\mathcal{R}'_m$ is $\mathcal{R}$ with $R_i$ replaced by $R'_m$. We consider only tasks whose original prompt 
yields code that passes the benchmark tests and discard mutants whose code fails to run. 

\inlineheadingbf{Faithfulness Testing}
A test $t$ \emph{kills} a mutant $m$ of requirement $R_i$ iff $t$ passes on $C$
but fails on $C'_m$, and the kill set is:
\begin{equation}
  \mathit{KillSet} \;=\; \{\, (t, R_i) \mid \exists\, m \in \mathit{Mut}(R_i) :
  \mathit{kills}(t, m) \,\} 
\end{equation}
A test $t$ that kills a mutant $m$ of $R_i$ should also cover $R_i$. A
\emph{faithful} prompt map $M$ should thus ensure $\mathit{covers}(t, R_i)$.

\inlineheadingit{Recall} Based on this observation, we define a \emph{link recall} of a prompt map $M$:
\begin{equation}
  \mathit{R}_{\mathrm{link}}(M) \;=\; \frac{|\{(t, R_i) \in \mathit{KillSet} \mid
  \mathit{covers}_{M}(t, R_i)\}|}{|\mathit{KillSet}|} 
\end{equation}
A prompt map that does not achieve 100\% recall is \emph{unfaithful}: every test that detects an altered requirement executes code that should be mapped to it. We measure independently \emph{fault recall} $R_{\mathrm{fault}}$ on the map $M'_m$ of the mutated code $C'_m$: 
it is the share of killing pairs $(t, m)$ for which $t$ executes a line of $M'_m(R_i)$ in $C'_m$, i.e., for which the failing test
leads to the altered requirement.

\inlineheadingit{Precision}
Killability implies coverage, but not the converse: a test can execute the code of a
requirement without detecting its alteration. A covered pair without a kill is thus
unconfirmed, but not necessarily wrong. We measure \emph{link precision} as the share
of covered pairs that a kill confirms:
\begin{equation}
  P_{\mathrm{link}}(M) \;=\; \frac{|\{(t, R_i) \in \mathit{KillSet} \mid
  \mathit{covers}(t, R_i)\}|}{|\{(t, R_i) \mid \mathit{covers}(t, R_i)\}|} .
\end{equation}
Because an unconfirmed link is not necessarily incorrect, link precision is a
pessimistic estimate of the true precision. We use it as a measure of comparison, i.e., we generally
prefer faithful prompt maps that are more precise.

\subsection{Evaluating Usefulness of Prompt Maps}\label{sec:usefull}
Testing and debugging on code often depend on the source map from the executed program back
to the source. Coverage tools report source lines because compilers can emit debug
information~\cite{li2020debug,yang2019automatic}, and debuggers use the same
information to relate a failing run to the lines responsible for it. Without the
source map, a test run cannot be related to what the developer wrote. An LLM-compiled
program has the same problem at a higher abstraction level: tests execute the
generated code, but the developer only wrote the prompt. A faithful prompt map plays the
role of debug information and lifts both applications to the prompt level, because
it relates tests to the requirements of the prompt instead of the lines of the code.
We see two applications: (1) to guide test generation towards uncovered requirements and (2) to guide debugging efforts.

\inlineheadingbf{Testing}
Prompts change: a developer edits a requirement and regenerates the code. The
existing test suite $T$ can serve as the regression suite that must detect any unintended
behavior changes. 
A faithful prompt map can show which requirements the suite exercises. 
A requirement that is not covered by any existing test is a coverage gap, 
and changes affecting such requirements may go undetected.
For code, coverage-guided test generation targets uncovered coverage goals~\cite{rojas2017whole}, with recent approaches using LLMs to generate tests for such gaps~\cite{altmayer2025coverup}.
With a prompt map, we can apply the same mechanics to test at prompt-level. 
In this case, the LLM generates tests from the prompt alone. Code is only generated
for guidance to recover coverage information. We compare prompt testing
with and without coverage guidance by providing the uncovered requirements to the LLM.
We simulate prompt changes with the mutants from Section~\ref{sec:mutation} and compare
the regressions that the resulting suites detect, i.e., the mutants that they kill.

\inlineheadingbf{Debugging}
When tests fail, a prompt map might help us to link failing tests back to requirements. Assuming
that the prompt is faulty, a failing test can then point us to a
requirement that might be wrong. Let $T_F$ and $T_P$ be the
failing and passing tests. For a requirement $R_i$, let
$e_f = |\{t \in T_F \mid \mathit{covers}(t, R_i)\}|$ and
$e_p = |\{t \in T_P \mid \mathit{covers}(t, R_i)\}|$ be the numbers of failing and
passing tests that cover it. We rank requirements with the Ochiai
coefficient~\cite{abreu2007accuracy}:
\begin{equation}
  \mathit{Ochiai}(R_i) \;=\; \frac{e_f}{\sqrt{|T_F|\,(e_f + e_p)}} ,
\end{equation}
and set it to $0$ if the denominator is zero. Instead of inspecting the complete prompt, a
developer can focus on the parts of the prompt, $\sigma(R_i)$, that potentially explain the
failure. We evaluate whether the altered requirement of a behavior-change mutant ranks among the
top suspects.

\section{Experimental Setup}

\subsection{Subjects}
\label{sec:subjects}

\noindent\textbf{GPT-6-Luna} is a cost-efficient model from OpenAI's GPT-6
family\footnote{
\url{https://developers.openai.com/api/docs/models/gpt-6-luna}}.
We access it through the API as \texttt{gpt-6-luna}, using
\texttt{medium} reasoning effort and the default temperature setting if not otherwise stated.

\noindent\textbf{Claude Sonnet 5.5} is a commercial model by Anthropic with reported strengths in coding and software engineering\footnote{
\url{https://www.anthropic.com/claude-sonnet-5-5}}.
We access it through the API as \texttt{claude-sonnet-5-5}, without overriding reasoning effort or specifying temperature.

\noindent\textbf{Qwen3.8-27B} is a 27-billion-parameter open-weight model
with coding and reasoning capabilities\footnote{
\url{https://huggingface.co/Qwen/Qwen3.8-27B-FP8}}.
We self-host its FP8-quantized variant using vLLM,
with temperature set to zero and default reasoning-effort.
For all three models and every run we use an output token limit of 32,768 tokens

We use GPT-6-Luna as our primary subject because it offers a favorable trade-off between cost and performance, enabling extensive generation, mutation, and localization experiments.
The other two models serve to assess whether the effects of the debug instruction
extend beyond a single model for specific tasks.

\subsection{Benchmarks}
\label{sec:datasets}

\begin{table}[t]
\caption{
Dataset, number of testcases, and requirement statistics. 
}\label{tab:datasets}
\centering
\begin{tabular}{@{}lrrrrrr@{}}
\toprule
\multirow{2}{*}{Dataset} & \multirow{2}{*}{Tasks} & \multirow{2}{*}{\begin{tabular}[c]{@{}r@{}}Avg. tests\\ per task\end{tabular}} & \multirow{2}{*}{\begin{tabular}[c]{@{}r@{}}Total\\ req.\end{tabular}} & \multicolumn{3}{r}{Requirements per task} \\ \cmidrule(l){5-7} 
                         &                        &                                                                                &                                                                       & Mean         & Std.          & Range        \\ \midrule
HumanEval+               & 164                    & 758                                                                         & 437                                                                   & 2.66         & 1.64        & 1--14        \\
LiveCodeBench            & 182                    & 40                                                                          & 737                                                                   & 4.05         & 1.81        & 1--12        \\ \bottomrule
\end{tabular}
\end{table}

We evaluate the subject systems on two popular coding benchmarks: HumanEval+~\cite{DBLP:conf/nips/LiuXW023} and LiveCodeBench~\cite{DBLP:conf/iclr/JainHGLYZWSSS25}.
An overview is provided in Table~\ref{tab:datasets}. HumanEval+ is composed of 164 Python programming problems.
LiveCodeBench is a continuously evolving benchmark of Coding Contest tasks, including algorithmic problems
from LeetCode, AtCoder, and Codeforces. We use LiveCodeBench (v6) that is composed of 182 tasks collected
between January and April, 2025. Each benchmark task comes with a natural language description and test
cases to evaluate the correctness of generated coding solutions. HumanEval+ contains 758 tests on average
and LiveCodeBench evaluates solution with around 40 tests. 

\inlineheadingit{Decomposition} We keep the decomposition fixed between code generation attempts. To this end,
we provide GPT-6-Luna with the natural language descriptions of the benchmark tasks and let it derive
a set of requirements described in the prompt. Each requirement comes with a unique requirement ID, a description
of the required behavior, and a set of quotes that link the requirement back to the prompt. A requirement
can link to multiple prompt spans such as descriptions, formal constraints, or test cases stated in the prompt.
Non-functional properties and input assumptions are ignored and not stated as testable objectives. An example of
a requirement list generated by GPT-6-Luna is shown in Figure~\ref{fig:humaneval126-debug-map}.

\inlineheadingit{Mutant Generation} We generate up to 10 mutants per benchmark task and requirement. To this end, 
a candidate requirement is given to the LLM with the request to weaken, negate, or perturb the requirement in 
a testable way (see Section~\ref{sec:mutation}). The result is a new requirement that is meaningfully different
from the source requirement. We map the requirement change back to the prompt by replacing the quoted
spans in the original prompt, thus producing a very localized change of the prompt. We test to ensure that
any mutation impacts the prompt semantically: From the mutated prompt, we generate a new code implementation
and run the reference test. We discard all mutants where not at least one test fails.

Table~\ref{tab:rq2-mutant-cohort} summarizes our mutation generation process. On HumanEval+ we generate
4,370 mutants and 7,370 mutants on LiveCodeBench. 160 and 316 are invalid respectively: They contain syntax errors or are incomplete. 
For 1,162 mutants on HumanEval+ and 2,523 mutants on LiveCodeBench are not
killed by the reference test suite. 3,048 mutants and 4,531 are confirmed by a killing test, which confirms
that the test exercises the mutated requirement.

\begin{table}[t]
\centering
\caption{
Statistics of Mutation Generation Process
}\label{tab:rq2-mutant-cohort}
\begin{tabular}{@{}l@{\hskip -4pt}rrr@{}}
\toprule
Statistic & HumanEval+ & LiveCodeBench & Total \\
\midrule
Tasks & 164 & 182 & 346 \\
Requirements & 437 & 737 & 1,174 \\
Total generated & 4,370 & 7,370 & 11,740 \\
\quad Invalid mutants (failed) & 160 & 316 & 476 \\
\quad Equal mutants (no killing test) & 1,162 & 2,523 & 3,685 \\
\quad Killed mutants & 3,048 & 4,531 & 7,579 \\
Avg. killed mutants per task & 18.59 & 24.90 & 21.90 \\
\bottomrule
\end{tabular}
\end{table}

\subsection{Evaluation Metrics}
To answer our research questions, we use the following metrics:

\inlineheadingit{Code generation} We measure code generation correctness with Pass@1~\cite{DBLP:journals/corr/abs-2107-03374} as the 
percentage of tasks of which the top-1 solution passes all test cases. As a measure
of cost, we report the number of output tokens (including reasoning tokens). 

\inlineheadingit{Faithfulness} We report link precision, link recall, and fault recall as defined in Section~\ref{sec:mutation}. Additionally, we report map unfaithfulness as the percentage of maps that do not achieve 100\% link recall.

\inlineheadingit{Testing: Detection rate} The percentage of mutants that are killed by an LLM-generated test.

\inlineheadingit{Debugging: EXAM score} The percentage of the prompt that needs to be inspected to find
the fault~\cite{renieres2003fault}. Lines are ranked according to their suspiciousness score
and read in this order. We also report the average lines to read until the fault is found.

\section{Results}
\begin{table}[]
\centering
\caption{Pass@1 results for with debug instructions (debug) and without (plain).
$\Delta$ denotes Pass@1(debug) minus Pass@1(plain) in percentage points.
}
\label{tab:rq1-performance}
\begin{tabular}{@{}lr@{\hskip 8pt}r@{\hskip 6pt}rr@{\hskip 10pt}r@{\hskip 6pt}r@{}}
\toprule
Model & \multicolumn{3}{c}{HumanEval+}                                   & \multicolumn{3}{c}{LiveCodeBench}                                \\ \cmidrule(lr){2-4} \cmidrule(l){5-7} 
                       & \multicolumn{1}{c}{plain} & \multicolumn{1}{c}{debug} & $\Delta$(pp) & \multicolumn{1}{c}{plain} & \multicolumn{1}{c}{debug} & $\Delta$(pp) \\ \midrule
GPT-6 Luna             &     92.1\%              & 92.7\%                 & $+0.6$        &        83.5\%         & 83.0\%                   & $-0.5$        \\
Claude Sonnet 5.5      &        95.1\%         & 95.7\%                   & $+0.6$        &       89.0\%           & 90.7\%                  & $+1.6$        \\
Qwen3.8-27B        &    93.3\%              & 92.7\%                  & $-0.6$        &       60.4\%           & 66.5\%                  & $+6.0$        \\ \bottomrule
\end{tabular}
\end{table}

\subsection{RQ1 - Impact on Code Generation}
\begin{figure}
    \centering
    \includegraphics[width=0.9\columnwidth]{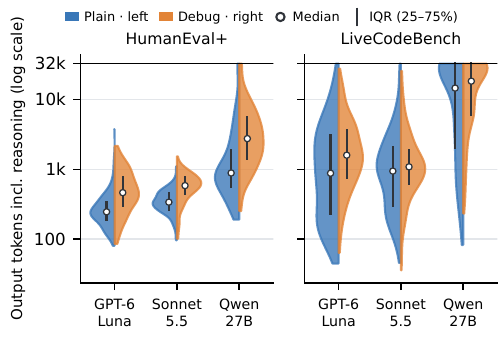}
    \caption{
Output tokens (including reasoning) with plain prompting (blue, left) and debugging on (orange, right). 
Note that the vertical axis uses a logarithmic scale and that our LLM runs had a max token limit of 32,768 tokens
    }
    \label{fig:token_usage}
\end{figure}

Table~\ref{tab:rq1-performance} shows the Pass@1 performance and the delta between them of our subject models when prompted with
and without debug instructions. Furthermore, Figure~\ref{fig:token_usage} depicts the impact of debug instructions on the output token usage. 

\inlineheadingit{Generation Performance} Debug instructions have no significant
negative impact on code generation performance. On HumanEval+, the differences
remain within $\pm0.6$ percentage points (pp) for all three models. On
LiveCodeBench, the differences are larger: GPT-6-Luna decreases by 0.5\,pp, whereas
Claude Sonnet 5.5 and Qwen3.8-27B increase by 1.6\,pp and 6.0\,pp, respectively.
According to McNemar's paired test ($p < 0.05$), only the improvement of
Qwen3.8-27B on LiveCodeBench is significant; all other differences are not.

\inlineheadingit{Impact on Token Consumption} We report the impact of the debug instructions
on the output token consumptions of our subject systems. As expected, output token consumption 
increases: Median usage rises from approximately 246.5 to 464.5 tokens
for GPT-6 Luna, from 339.5 to 586.5 for Claude Sonnet 5.5, and from 890 to
2,763.5 for Qwen. 
On LiveCodeBench, the corresponding medians rise from 882 to 1,599, from 947 to 1,089.5, and from 14,616.5 to 18,354 tokens, respectively. 
For the longer and more complex LiveCodeBench tasks, the relative increase is less pronounced, particularly for Sonnet and Qwen, although median output still increases for every model. 
Qwen has the highest median output-token count under both conditions on both datasets.

\llbox{\textbf{Finding:} Debug instructions have no significant negative impact on code generation performance of modern LLMs. 
Instructing the LLM to provide additional debug information increases, as expected, the median token consumption by a factor of up to 3.1x. This implies that debug instructions can be used without negatively impacting code performance at the cost of higher token consumption.}

\subsection{RQ2 - Faithfulness of Prompt Maps}
\label{sec:rq2-results}

\begin{table}[t]
\caption{
Link metrics and fault recall per benchmark (values in percent; Std.\ is the population standard
deviation).
}
\label{tab:rq2-faithfulness}
\centering
\small
\begin{tabular}{@{}lrr@{}}
\toprule
Metric & HumanEval+ & LiveCodeBench \\
\midrule

Link recall $R_{\mathrm{link}}$ & & \\
\quad Mean & 88.79 & 92.31 \\
\quad Median & 100.00 & 100.00 \\
\quad Std. & 21.06 & 18.74 \\
\addlinespace[3pt]
Link precision $P_{\mathrm{link}}$ & & \\
\quad Mean & 85.16 & 86.48 \\
\quad Median & 99.37 & 94.00 \\
\quad Std. & 23.23 & 17.76 \\
\addlinespace[3pt]
Fault recall $R_{\mathrm{fault}}$ & & \\
\quad Mean & 92.24 & 89.50 \\
\quad Median & 99.87 & 93.02 \\
\quad Std. & 15.18 & 11.82 \\
\bottomrule
\end{tabular}
\end{table}

To answer RQ2, we consider 148 HumanEval+ tasks and 141 LiveCodeBench tasks where GPT-6-Luna consistently produce a coding solution that passes all tests for the standard and the debugging prompt. 
We use these as references for the mutation process: A mutant is killed by a test if it passes the code solution generated from the original prompt, but fails on the
code generated from the mutant. Table~\ref{tab:rq2-faithfulness} summarizes our results. 

\begin{figure}
    \centering
    \includegraphics[width=0.87\columnwidth]{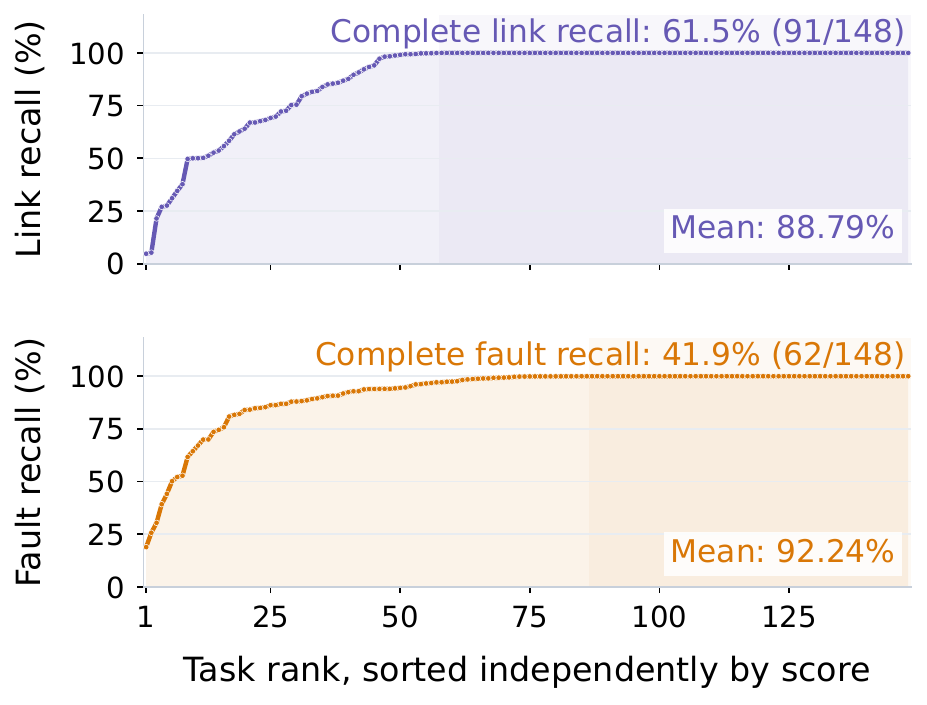}
    \caption{
    Link recall (top) and fault recall (bottom) per task on HumanEval+ (148 tasks), sorted independently in ascending order. 
    Mean recall is shown at the bottom right of each graph.
    }
    \label{fig:recall}
\end{figure}

\inlineheadingit{Faithfulness} A faithful prompt map should ensure that any link
between code and requirement discovered via mutation testing is also present in the
map. 
On average, the maps contain 88.79\% of the discovered links on HumanEval+ and
92.31\% on LiveCodeBench. For 61.5\% of the HumanEval+ tasks (91 of 148)  and
63.8\% of the LiveCodeBench tasks (90 of 141), link recall is 100\%, i.e., mutation
testing finds no evidence of unfaithfulness
(Figure~\ref{fig:recall} top).

\inlineheadingit{Link precision} A prompt map should also link code only to
requirements that the code implements. Mutation testing can confirm a link, but it
cannot refute one: a test may execute the code of a requirement without detecting its
alteration. We thus use link precision as a lower bound to true precision and report it in Table~\ref{tab:rq2-faithfulness}. 
On average, at least 85.16\% of the links claimed on HumanEval+ and 86.48\% on LiveCodeBench are confirmed by mutation testing, with medians of 99.37\% and 94.00\%.

\inlineheadingit{Fault recall} A faithful prompt map should also allow us to link
a failing test back to the altered requirement. When a test detects an alteration,
it executes code that the map of the altered code attributes to that requirement.
On average, this holds for 92.24\% of the detecting tests on HumanEval+ and 89.50\%
on LiveCodeBench, with medians of 99.87\% and 93.02\% (Table~\ref{tab:rq2-faithfulness}).
Fault recall is independent of link recall: We compute fault recall on
the prompt map generated for the mutated prompt. Still, the
recall remains similarly high. the bottom part of Figure~\ref{fig:recall} shows that a tail of tasks lowers the mean: on
HumanEval+, 41.9\% of the tasks reach 100\%, 77.0\% reach at least 90\%, and the
lowest task still has a fault recall of about 20\%.

\inlineheadingit{Consistency Across Models} Table~\ref{tab:reference-model-prf} shows link precision, recall, and F1 across models. On HumanEval+, link recall is between 86.8\% and 88.8\% and precision between 85.0\% and 86.5\%. On LiveCodeBench, GPT-6-Luna and Claude Sonnet 5.5 reach recall of 92.3\% and 91.3\%. Qwen3.8-27B achieves a lower recall of 70.7\% on LiveCodeBench. This stems from 31 tasks where Qwen produces unusable outputs, which we count here as empty prompt maps;  without them, its recall is 90.7\% and its precision 87.0\%. Excluding the unusable outputs, the three models are within about two percentage points of each other on both link recall and link precision, so the faithfulness we
observe is similar across models, and the open-weight model is comparable to the closed ones.

\begin{table}[t]
\centering
\caption{
Link metrics across models per benchmark (values in percent). 
$*$Qwen produces unusable results on 31 benchmark tasks which we count as empty prompt maps.
}
\label{tab:reference-model-prf}
\begin{tabular}{@{}lrrrrrr@{}}
\toprule
 & \multicolumn{3}{c}{HumanEval+}
 & \multicolumn{3}{c}{LiveCodeBench} \\
\cmidrule(lr){2-4}\cmidrule(l){5-7}
Model & Prec. & Recall & F1 
      & Prec. & Recall & F1 \\
\midrule
GPT-6 Luna        & 85.16 & 88.79 & 86.94 & 86.48 & 92.31 & 89.30  \\
Claude Sonnet 5.5 & 84.96 & 88.77 & 86.82 & 86.52 & 91.34 & 88.87  \\
Qwen3.8 27B$^{*}$ & 86.50 & 86.82 & 86.66 & 89.82 & 70.73 & 79.14  \\
\bottomrule
\end{tabular}
\end{table}

\inlineheadingit{Comparison with Post-hoc Maps} Instead of generating prompt maps
\emph{during} code generation, prompt maps can be created after the fact. We compare
the faithfulness of maps generated with the debug instruction to such \emph{post-hoc
maps}, which annotate the code after it has been generated without the debug
instruction. We provide GPT-6-Luna with the prompt, the requirements, and the generated code, and
request it to link the code to the requirements in the same format as the debug
instruction. Table~\ref{tab:rq2-posthoc} shows the comparison. On LiveCodeBench, maps
generated with the debug instruction have higher link recall (92.3\% vs.\ 87.8\%)
and equal precision (86.5\% vs.\ 86.4\%). On HumanEval+, post-hoc maps have
higher link recall (92.5\% vs.\ 88.8\%), but the debug instruction yields higher
precision (85.2\% vs.\ 80.7\%). Debug maps have a higher F1-score on both benchmarks.
Maps emitted during generation are thus at least competitive with post-hoc
generation, without requiring a second pass over the code.

\llbox{\textbf{Finding:} LLM-generated prompt maps contain 88.79--92.31\% of links that are discovered via mutation, and for 62--64\% of tasks we find no evidence of unfaithfulness. Additionally, at least 85--86\% of links are confirmed and for 90-95\% the failing tests link back to the faulty requirement. Mutation testing nevertheless reveals unfaithful maps for 36--39\% of the tasks. This suggests potential for prompt maps, while work is needed to increase their faithfulness.}

\begin{table}[t]
\caption{
Comparison between Prompt maps created directly with debug instructions (debug) and with post-hoc generation (post-hoc). (All values in percent)
}\label{tab:rq2-posthoc}
\centering
\small
\begin{tabular}{@{}lrrrr@{}}
\toprule
& \multicolumn{2}{c}{HumanEval+}
& \multicolumn{2}{c}{LiveCodeBench} \\
\cmidrule(lr){2-3}\cmidrule(l){4-5}
Link Metric & post-hoc map & debug & post-hoc map & debug \\
\midrule
\addlinespace
Precision  &  80.74             & \textbf{ 85.16}   & 86.38     & \textbf{86.48}\\
Recall     & \textbf{92.50}     & 88.79             & 87.83     & \textbf{92.31}\\
\midrule
F1-Score         &   86.22      & \textbf{86.94}    & 87.10     & \textbf{89.30}\\
\bottomrule
\end{tabular}
\end{table}

\subsection{RQ3 - Usefulness of Prompt Maps}\label{sec:rq3}
To evaluate the usefulness of prompt maps and answer RQ3, we apply the prompt maps 
in two scenarios: (a) prompt-level regression testing and (b) debugging.

\inlineheadingit{Prompt-Level Regression Testing} 
We treat the prompt as the main artifact under test and the generated code
as its executable realization, regenerated by a user when the prompt changes.
We compare unguided test generation from the prompt with test generation guided by the
coverage of requirements, which we obtain from the prompt maps. Both variants start from an empty 
test suite and have up to six attempts to
strengthen it. A test that fails on the code of the original prompt is discarded and
counts as an attempt. The unguided variant receives the full prompt in each attempt.
The guided variant runs the generated tests, uses the prompt map to determine which
requirements are still 
uncovered, and asks the LLM for a test for one uncovered
requirement $R_i$, providing the full prompt and $R_i$. Neither variant sees the generated code.
We then count the mutants of the prompt (Section~\ref{sec:mutation}) that are killed by the resulting 
suites, i.e.,
the regressions each variant detects.

Table~\ref{tab:rq3-guidance} shows the share of mutants that the resulting suites
kill. On HumanEval+, coverage-guided testing kills 32.6\% of the mutants compared to
22.2\% for unguided testing (+10.4\,pp). On LiveCodeBench, the improvement is smaller
(18.2\% vs.\ 16.7\%, +1.5\,pp). Guidance has nothing to steer
when a single test already covers all requirements, so we also consider the 64
HumanEval+ tasks and 28 LiveCodeBench tasks that have an initial coverage gap after
the first unguided test, which both variants share. For these tasks, guidance kills
40.2\% instead of 16.0\% of the mutants on HumanEval+ (+24.2\,pp) and 29.9\% instead
of 17.4\% on LiveCodeBench (+12.5\,pp). \emph{Prompt maps can thus be used
to steer coverage-guided prompt testing.}

\begin{table}[t]
\caption{
Regression testing of the prompt.  Share of mutants (\%)
killed by the suites of unguided and coverage-guided prompt testing, averaged over
tasks, for all tasks and for the tasks with an initial coverage gap after generating a random unguided test. 
}
\label{tab:rq3-guidance}
\centering
\small
\begin{tabular}{@{}l@{\hskip -1pt}rrrr@{}}
\toprule
& \multicolumn{2}{c}{HumanEval+}
& \multicolumn{2}{c}{LiveCodeBench} \\
\cmidrule(lr){2-3}\cmidrule(l){4-5}
Tasks & unguided & cov.-guided & unguided & cov.-guided \\
\midrule
All tasks  & 22.2 & \textbf{32.6} & 16.7 & \textbf{18.2} \\
With Cov. Gap   & 16.0 & \textbf{40.2} & 17.4 & \textbf{29.9} \\
\bottomrule
\end{tabular}
\end{table}

\inlineheadingit{Debugging} We assume that failing tests are debugged at the
prompt-level: the prompt is faulty while the code implements the faulty behavior correctly. 
Hence, when a test fails, we assume that a developer inspects
the prompt to find the line that causes the failure. We simulate this with the mutants
of the prompt that are killed by the reference test suite of RQ2, and we rank
\emph{lines in the prompt} by the Ochiai coefficient. To this end, we make use of the
fact that prompt maps relate code to requirements and thereby to prompt spans: the
Ochiai score of a requirement, computed from the coverage that the map of the mutated
code attributes to it, is assigned to each line of its spans $\sigma(R_i)$. We compare this ranking 
to inspecting the lines of the prompt in random order and from top to bottom.

On HumanEval+, a developer who follows the Ochiai ranking of the prompt map inspects
1.93 lines on average, which is 11.0\% of the prompt, compared to 7.47 lines (42.8\%)
for top-to-bottom inspection and 8.30 lines (47.2\%) for random inspection. On
LiveCodeBench, the prompt map reduces the inspected lines from 8.09 (12.2\%) for
top-to-bottom inspection to 3.94 (6.2\%). Top-to-bottom inspection is a strong
baseline on LiveCodeBench, where the altered requirement tends to appear early in the
prompt, but the prompt map still halves the effort. 

\llbox{\textbf{Finding:} Requesting prompt maps can be useful. Coverage
guided by a prompt map detects more regressions than unguided testing, by 10.4\,pp
on HumanEval+ and 1.5\,pp on LiveCodeBench, and by 24.2\,pp and 12.5\,pp for tasks
with an initial coverage gap. When a test fails, the Ochiai ranking of the prompt map
leads to the faulty requirement after inspecting 2 and 4 prompt lines on average,
compared to 7.5 and 8.1 lines for top-to-bottom inspection.}

\begin{table}[t]
\centering
\caption{
Prompt fault localization.
avg. Lines is the average number of prompt lines inspected until and including the first affected line.
Values are mutant means; 
EXAM is normalized within each prompt before averaging. 
Lower values are better.
}\label{tab:rq3-inspection}
\begin{tabular}{@{}l@{\hskip -2pt}rrrr@{}}
\toprule
 & \multicolumn{2}{c}{HumanEval+}
 & \multicolumn{2}{c}{LiveCodeBench} \\
\cmidrule(lr){2-3}\cmidrule(l){4-5}
Strategy
 & EXAM(\%) & avg. Lines 
 & EXAM(\%)  & avg. Lines \\
\midrule
Random                  & 47.24 & 8.30      & 48.31  &   31.76  \\
Top-to-bottom           & 42.78 & 7.47      & 12.22  &   8.09    \\
Prompt Maps (Ochiai)    & 11.04 &  1.93     & 6.22   &   3.94  \\
\bottomrule
\end{tabular}

\end{table}

\section{Discussion And Threats to Validity}\label{sec:discussion}

\subsection{Discussion}
\noindent\textbf{When LLMs Are the Compiler.} Our experiments are motivated by a
thought experiment: \emph{What do we wish from an LLM if we accept it as a
compiler?} 
We wish for what compilers give developers today. 

We believe that LLMs should be able to provide debug information without altering the behavior of the generated code. 
We find that requesting a prompt map does not significantly impair Pass@1 (RQ1). 

We believe that LLM providers should ensure that this debug information is faithful. 
We find that LLMs can generate largely faithful prompt maps, but we are far away from ensuring it. Mutation testing reveals unfaithful maps for 36--39\% of the tasks (RQ2). 

We believe that debug information should be provided in a form that other tools can build upon. 
We find that prompt maps can lift two traditional software engineering methods, coverage-guided testing
and fault localization, to the level of the prompt (RQ3). 
Overall, our empirical study of
LLM-provided prompt maps suggests that LLMs can provide useful compiler-like
information, but that, unlike for a compiler, this information cannot yet be fully trusted.

\inlineheadingbf{When LLMs Are Not the Compiler} For 26.6\% of the mutants on
HumanEval+ (1,162) and 34.2\% on LiveCodeBench (2,523), no test of the reference set
kills the mutant (Table~\ref{tab:rq2-mutant-cohort}). There are three possible
reasons: (a) the mutation preserves the semantics of the prompt, (b) the reference
tests do not exercise the changed behavior, or (c) the LLM does not implement the
change. For 91 of these HumanEval+ mutants (7.8\%) and 176 of these LiveCodeBench mutants
(7.0\%), the prompt map directly shows that the LLM does not implement the change,
i.e., the generated code has no line that the map links to the mutated requirement.
Manual inspections confirm that the LLM, in contrast to what we expect from a
compiler, rejects a change that is nonsensical or contradicts other parts of the
prompt. Figure~\ref{list:example1} shows an example of a mutation that GPT-6-Luna does not
implement. For HumanEval/12, the mutation replaces \texttt{return the longest one}
with \texttt{return the string at index floor((n - 1) / 2)}, where $n$ is the number
of strings. The mutation contradicts signature and surrounding requirements (Req2).
The LLM documents its refusal as a comment, and the prompt map
\emph{faithfully} links no line to the mutated requirement.

\begin{figure}[t]
\centering
\begingroup
\newsavebox{\heTwelvePromptBox}
\newsavebox{\heTwelveCodeBox}

\begin{lrbox}{\heTwelvePromptBox}
\begin{minipage}{\dimexpr\columnwidth-16pt\relax}
\small\raggedright
\textbf{Mutated prompt}\par\smallskip
Out of list of strings,
{\setlength{\fboxsep}{0pt}%
\colorbox{red!12}{\strut return the string at index}
\colorbox{red!12}{\strut floor((n - 1) / 2)}} \textbf{[Req1]}.
Return the first one in case of multiple strings of the same length \textbf{[Req2]}.
Return None in case the input list is empty \textbf{[Req3]}.
\end{minipage}
\end{lrbox}

\begin{lrbox}{\heTwelveCodeBox}
\begin{minipage}{\dimexpr\columnwidth-16pt\relax}
\small\raggedright
\textbf{Generated function}\par\smallskip
\begin{lstlisting}[
  language=Python,
  escapeinside={(*@}{@*)},
  basicstyle=\ttfamily\small,
  keywordstyle=\color{blue!65!black}\bfseries,
  stringstyle=\color{teal!65!black},
  commentstyle=\color{black!65}\itshape,
  identifierstyle=\color{black!90},
  columns=fullflexible,
  keepspaces=true,
  showstringspaces=false,
  breaklines=true,
  breakatwhitespace=true,
  linewidth=\linewidth,
  frame=none,
  numbers=none,
  aboveskip=0pt,
  belowskip=0pt
]
from typing import List, Optional

def longest(strings: List[str]) -> Optional[str]:
   # The stated middle-index rule conflicts
   # with the longest-string/tie rule.
   # This implementation returns 
   # the first longest string.
   if not strings:
      return None (*@\textbf{\texttt{\# Req3}}@*)
   return max(strings, key=len) (*@\textbf{\texttt{\# Req2}}@*)
\end{lstlisting}
\end{minipage}
\end{lrbox}

\scalebox{0.95}{%
\begin{tikzpicture}[
  examplebox/.style={
    draw=black!25,
    fill=black!1,
    line width=0.4pt,
    rounded corners=2pt,
    inner sep=7pt,
    outer sep=0pt,
    anchor=north west
  }
]
\node[examplebox] (prompt) at (0,0) {\usebox{\heTwelvePromptBox}};
\node[examplebox] (code) at ([yshift=-7pt]prompt.south west)
  {\usebox{\heTwelveCodeBox}};
\end{tikzpicture}
} 
\endgroup
\caption{Mutated prompt and generated function (HumanEval/12).
Red shading marks the changed requirement. Slightly edited for presentation.}
\label{fig:faithful-omission-he12}
\label{list:example1}
\label{lst:faithful-omission-he12}
\end{figure}

\subsection{Threats to Validity}

\inlineheadingbf{Construct Validity} A threat to construct validity is that our
operationalization of faithfulness may not match what developers consider a correct
prompt map. We define a map as faithful if it links each requirement to the code that
implements it (Section~\ref{sec:mutation}) and evaluate this with a necessary
condition: a test that detects the alteration of a requirement must execute code that
the map links to it. A map can satisfy this condition while linking lines that a
developer would not attribute to the requirement, and a map that fails it may still
be considered sensible by a developer. We apply mutation testing to maps labeled by humans: 
we manually labeled the code lines of each requirement for 17 HumanEval+ tasks (10\%). Evaluated with the same
procedure, these human maps reach a link recall of 93.27\% and a link precision of
80.15\%. We use them as a reference, not as ground truth, as is common in the
evaluation of links between requirements and code: human labels capture what a human
considers plausible, which need not coincide with what the code actually depends
on~\cite{jacovi2020towards}, so the gap to 100\% may stem from the labels as well as
from our measures. 
The lower precision of the human maps is consistent with precision being a lower bound.

Additionally, just as mutation testing can only refute the adequacy of a test suite,
it can here only refute the completeness of a prompt map, but not establish it.
Furthermore, our precision measure only establishes a lower bound on true map
precision. Still, both measures are valid for comparing maps: the same criterion and procedure
apply to every map, and a map that misses more links obtains a lower recall.
Precision is a lower bound and thus only comparable
between maps of similar recall.

\inlineheadingbf{Internal Validity} Our validation assumes that an LLM acts as a
compiler: it implements the prompt as written. A test that fails on the code of the
mutated prompt but passes on the code of the original prompt hence reflects the
mutation. \emph{Today's LLMs are, however, not compilers.} We have seen
in Section~\ref{sec:discussion} that not every mutation is reflected in
the code and, due to the nondeterminism of LLMs, they might make changes to the
code that are unrelated to the mutation. In the latter case, a test may then fail for a reason 
unrelated to the altered requirement. Such a kill is not covered by the code that the map links to the
requirement, so it lowers link recall, which makes our recall estimate conservative. 

The same threat affects 
the generation of prompt maps: across two generations from
the same prompt, an LLM might generate different code with different prompt maps. In
our experiments, we thus evaluate prompt maps only for tasks where the LLM
consistently produced code that passes all tests, and thus
implements the requirements as far as the tests can tell. This restricts our
evaluation to tasks that the LLM solves reliably (148 of 164 on HumanEval+ and
141 of 182 on LiveCodeBench), and the faithfulness of maps for harder tasks may differ.

Additionally, we evaluated the regeneration consistency of prompt maps: we regenerated the programs and compared 
Jaccard similarity of the coverage sets (set of covering tests per requirement). 
Over 148 HumanEval+ and 141 LiveCodeBench tasks, the mean consistency is 94.55\% and 93.86\%, the median is
100\% on both, and 75.68\% and 67.38\% of the tasks have completely identical coverage. 
The observed associations are thus largely stable, although individual maps vary, and generation variability remains a threat.

\inlineheadingbf{External Validity} The generalization of our results may be limited by
the choice of datasets and language models. We evaluate on HumanEval+ and
LiveCodeBench, which are widely used coding benchmarks. However, these benchmarks
consist of isolated programming problems with natural language descriptions that are
relatively concise. The faithfulness of prompt maps might differ in industrial projects,
longer requirement documents, or prompts that are less precise. Furthermore, our study is limited to three models from commonly 
used open (Qwen) and closed (GPT and Claude) model families. Other models, such as larger variants or
other families, may provide more or less faithful prompt maps. In addition, our experiments focus on Python code generation tasks. Whether our
faithfulness results generalize to other coding benchmarks, programming languages, or
agentic systems remains an open question.

\section{Conclusion}
If LLMs are to act as a compiler, developers need an LLM to provide what a compiler
provides: concrete debug information that relates the generated code
back to the prompt. We studied whether an LLM can provide such a map itself, a prompt
map from the generated code to the requirements of the prompt, and proposed
a way to test the faithfulness of the generated prompt maps: a test that detects
an altered requirement should execute the code that links back to it. Across three models and two
benchmarks, requesting prompt maps does not significantly impair code generation, and
the maps contain approximately 80-90\% of the links that mutation testing discovers. 

Beyond faithfulness,
prompt maps enable us to lift established software engineering methods to the level of the prompt.
Used as part of coverage-guided testing and for debugging, the maps help to detect
more regressions and reduce the number of lines to be inspected to find faulty prompt lines. However, our evaluation
also uncovers unfaithfulness in prompt maps, e.g., links between tests and requirements that mutation
testing discovers but that are not reflected in the prompt map. Therefore, prompt maps need to be checked before they can be trusted, and our
criterion provides a way to do so with concrete counterexamples. Future work should
study other programming languages and agentic settings, and use the criterion to check
and improve the faithfulness of maps that models provide natively.

\inlineheadingbf{Replication Package and AI-usage disclosure}
All experimental data, generated programs, mutants, and scripts required to reproduce our results are publicly available in our replication package on Zenodo~\cite{promptmaps_replication}.
Parts of the experimental and plot scripts were developed with the assistance of Codex.

\IEEEtriggeratref{36} 
\bibliographystyle{IEEEtranS}
\bibliography{literature}

@article{DBLP:journals/corr/abs-2107-03374,
  author       = {Mark Chen and
                  Jerry Tworek and
                  Heewoo Jun and
                  Qiming Yuan and
                  Henrique Pond{\'{e}} de Oliveira Pinto and
                  Jared Kaplan and
                  Harri Edwards and
                  Yuri Burda and
                  Nicholas Joseph and
                  Greg Brockman and
                  Alex Ray and
                  Raul Puri and
                  Gretchen Krueger and
                  Michael Petrov and
                  Heidy Khlaaf and
                  Girish Sastry and
                  Pamela Mishkin and
                  Brooke Chan and
                  Scott Gray and
                  Nick Ryder and
                  Mikhail Pavlov and
                  Alethea Power and
                  Lukasz Kaiser and
                  Mohammad Bavarian and
                  Clemens Winter and
                  Philippe Tillet and
                  Felipe Petroski Such and
                  Dave Cummings and
                  Matthias Plappert and
                  Fotios Chantzis and
                  Elizabeth Barnes and
                  Ariel Herbert{-}Voss and
                  William Hebgen Guss and
                  Alex Nichol and
                  Alex Paino and
                  Nikolas Tezak and
                  Jie Tang and
                  Igor Babuschkin and
                  Suchir Balaji and
                  Shantanu Jain and
                  William Saunders and
                  Christopher Hesse and
                  Andrew N. Carr and
                  Jan Leike and
                  Joshua Achiam and
                  Vedant Misra and
                  Evan Morikawa and
                  Alec Radford and
                  Matthew Knight and
                  Miles Brundage and
                  Mira Murati and
                  Katie Mayer and
                  Peter Welinder and
                  Bob McGrew and
                  Dario Amodei and
                  Sam McCandlish and
                  Ilya Sutskever and
                  Wojciech Zaremba},
  title        = {Evaluating Large Language Models Trained on Code},
  journal      = {CoRR},
  volume       = {abs/2107.03374},
  year         = {2021},
  url          = {https://arxiv.org/abs/2107.03374},
  eprinttype   = {arXiv},
  eprint       = {2107.03374},
  bibsource    = {dblp computer science bibliography, https://dblp.org}
}

@inproceedings{DBLP:conf/icse/0004CC17,
  author       = {Jin Guo and
                  Jinghui Cheng and
                  Jane Cleland{-}Huang},
  editor       = {Sebasti{\'{a}}n Uchitel and
                  Alessandro Orso and
                  Martin P. Robillard},
  title        = {Semantically enhanced software traceability using deep learning techniques},
  booktitle    = {Proceedings of the 39th International Conference on Software Engineering,
                  {ICSE} 2017, Buenos Aires, Argentina, May 20-28, 2017},
  pages        = {3--14},
  publisher    = {{IEEE} / {ACM}},
  year         = {2017},
  url          = {https://doi.org/10.1109/ICSE.2017.9},
  doi          = {10.1109/ICSE.2017.9},
  bibsource    = {dblp computer science bibliography, https://dblp.org}
}

@article{DBLP:journals/tse/AntoniolCCLM02,
  author       = {Giuliano Antoniol and
                  Gerardo Canfora and
                  Gerardo Casazza and
                  Andrea De Lucia and
                  Ettore Merlo},
  title        = {Recovering Traceability Links between Code and Documentation},
  journal      = {{IEEE} Trans. Software Eng.},
  volume       = {28},
  number       = {10},
  pages        = {970--983},
  year         = {2002},
  url          = {https://doi.org/10.1109/TSE.2002.1041053},
  doi          = {10.1109/TSE.2002.1041053},
  bibsource    = {dblp computer science bibliography, https://dblp.org}
}

@inproceedings{DBLP:conf/icse/Fuchbeta0KLETK25,
  author       = {Dominik Fuch{\ss} and
                  Tobias Hey and
                  Jan Keim and
                  Haoyu Liu and
                  Niklas Ewald and
                  Tobias Thirolf and
                  Anne Koziolek},
  title        = {LiSSA: Toward Generic Traceability Link Recovery Through Retrieval-
                  Augmented Generation},
  booktitle    = {47th {IEEE/ACM} International Conference on Software Engineering,
                  {ICSE} 2025, Ottawa, ON, Canada, April 26 - May 6, 2025},
  pages        = {1396--1408},
  publisher    = {{IEEE}},
  year         = {2025},
  url          = {https://doi.org/10.1109/ICSE55347.2025.00186},
  doi          = {10.1109/ICSE55347.2025.00186},
  bibsource    = {dblp computer science bibliography, https://dblp.org}
}

@article{PapadakisK00TH19,
  author       = {Mike Papadakis and
                  Marinos Kintis and
                  Jie Zhang and
                  Yue Jia and
                  Yves Le Traon and
                  Mark Harman},
  title        = {Chapter Six - Mutation Testing Advances: An Analysis and Survey},
  journal      = {Adv. Comput.},
  volume       = {112},
  pages        = {275--378},
  year         = {2019},
  url          = {https://doi.org/10.1016/bs.adcom.2018.03.015},
  doi          = {10.1016/BS.ADCOM.2018.03.015},
}

@article{altmayer2025coverup,
  author       = {Juan Altmayer Pizzorno and
                  Emery D. Berger},
  title        = {CoverUp: Effective High Coverage Test Generation for Python},
  journal      = {Proc. {ACM} Softw. Eng.},
  volume       = {2},
  number       = {{FSE}},
  pages        = {2897--2919},
  year         = {2025},
  url          = {https://doi.org/10.1145/3729398},
  doi          = {10.1145/3729398},
  bibsource    = {dblp computer science bibliography, https://dblp.org}
}

@misc{promptmaps_replication,
  title     = {Replication Package for: "When LLMs
               Are the Compiler: Evaluating the
               Faithfulness of LLM-Generated Prompt Maps"},
  author    = {anonymous},
  publisher = {Zenodo},
  year      = {2026},
  doi       = {10.5281/zenodo.23889391},
  url       = {https://doi.org/10.5281/zenodo.23889391}
}

@inproceedings{DBLP:conf/iclr/JainHGLYZWSSS25,
  author       = {Naman Jain and
                  King Han and
                  Alex Gu and
                  Wen{-}Ding Li and
                  Fanjia Yan and
                  Tianjun Zhang and
                  Sida Wang and
                  Armando Solar{-}Lezama and
                  Koushik Sen and
                  Ion Stoica},
  title        = {LiveCodeBench: Holistic and Contamination Free Evaluation of Large
                  Language Models for Code},
  booktitle    = {The Thirteenth International Conference on Learning Representations,
                  {ICLR} 2025, Singapore, April 24-28, 2025},
  publisher    = {OpenReview.net},
  year         = {2025},
  url          = {https://openreview.net/forum?id=chfJJYC3iL},
  bibsource    = {dblp computer science bibliography, https://dblp.org}
}

@inproceedings{DBLP:conf/nips/LiuXW023,
  author       = {Jiawei Liu and
                  Chunqiu Steven Xia and
                  Yuyao Wang and
                  Lingming Zhang},
  editor       = {Alice Oh and
                  Tristan Naumann and
                  Amir Globerson and
                  Kate Saenko and
                  Moritz Hardt and
                  Sergey Levine},
  title        = {Is Your Code Generated by ChatGPT Really Correct? Rigorous Evaluation
                  of Large Language Models for Code Generation},
  booktitle    = {Advances in Neural Information Processing Systems 36: Annual Conference
                  on Neural Information Processing Systems 2023, NeurIPS 2023, New Orleans,
                  LA, USA, December 10 - 16, 2023},
  year         = {2023},
  url          = {http://papers.nips.cc/paper\_files/paper/2023/hash/43e9d647ccd3e4b7b5baab53f0368686-Abstract-Conference.html},
  bibsource    = {dblp computer science bibliography, https://dblp.org}
}

@inproceedings{kim2027rethinking,
  title={Rethinking Mutation Testing When the Natural Language Specification Is the Program},
  author={Kim, Jinhan and Tonella, Paolo},
  booktitle={Proceedings of the 2027 IEEE/ACM 49th International Conference on Software Engineering},
  year={2027}
}

@article{tambon2026prompt,
  author       = {Florian Tambon and
                  Michael Konstantinou and
                  Cedric Richter and
                  Charles Chenouard and
                  Mark Harman and
                  Mike Papadakis},
  title        = {Prompt Coverage Adequacy},
  journal      = {CoRR},
  volume       = {abs/2607.02057},
  year         = {2026},
  url          = {https://doi.org/10.48550/arXiv.2607.02057},
  doi          = {10.48550/ARXIV.2607.02057},
  eprinttype   = {arXiv},
  eprint       = {2607.02057},
  bibsource    = {dblp computer science bibliography, https://dblp.org}
}

@book{ammann2008introduction,
  author       = {Paul Ammann and
                  Jeff Offutt},
  title        = {Introduction to Software Testing},
  publisher    = {Cambridge University Press},
  year         = {2008},
  url          = {https://doi.org/10.1017/CBO9780511809163},
  doi          = {10.1017/CBO9780511809163},
  isbn         = {978-0-521-88038-1},
  bibsource    = {dblp computer science bibliography, https://dblp.org}
}

@inproceedings{zhang2025exploring,
  author       = {Hongbin Zhang and
                  Shihao Gao and
                  Yang Liu and
                  Mingjie Xing and
                  Yanjun Wu and
                  Chen Zhao},
  title        = {Exploring the Feasibility of End-to-End Large Language Model as a
                  Compiler},
  booktitle    = {International Joint Conference on Neural Networks, {IJCNN} 2025, Rome,
                  Italy, June 30 - July 5, 2025},
  pages        = {1--8},
  publisher    = {{IEEE}},
  year         = {2025},
  url          = {https://doi.org/10.1109/IJCNN64981.2025.11229275},
  doi          = {10.1109/IJCNN64981.2025.11229275},
  bibsource    = {dblp computer science bibliography, https://dblp.org}
}

@inproceedings{marcondes2023large,
  author       = {Francisco Supino Marcondes and
                  Jos{\'{e}} Jo{\~{a}}o Almeida and
                  Paulo Novais},
  editor       = {Alberto Sim{\~{o}}es and
                  Mario Marcelo Ber{\'{o}}n and
                  Filipe Portela},
  title        = {Large Language Models: Compilers for the 4{\^{}}\{th\} Generation
                  of Programming Languages? (Short Paper)},
  booktitle    = {12th Symposium on Languages, Applications and Technologies, {SLATE}
                  2023, Vila do Conde, Portugal, June 26-28, 2023},
  series       = {OASIcs},
  volume       = {113},
  pages        = {10:1--10:8},
  publisher    = {Schloss Dagstuhl - Leibniz-Zentrum f{\"{u}}r Informatik},
  year         = {2023},
  url          = {https://doi.org/10.4230/OASIcs.SLATE.2023.10},
  doi          = {10.4230/OASICS.SLATE.2023.10},
  bibsource    = {dblp computer science bibliography, https://dblp.org}
}

@article{liang2025prompts,
  author       = {Jenny T. Liang and
                  Melissa Lin and
                  Nikitha Rao and
                  Brad A. Myers},
  title        = {Prompts Are Programs Too! Understanding How Developers Build Software
                  Containing Prompts},
  journal      = {Proc. {ACM} Softw. Eng.},
  volume       = {2},
  number       = {{FSE}},
  pages        = {1591--1614},
  year         = {2025},
  url          = {https://doi.org/10.1145/3729342},
  doi          = {10.1145/3729342},
  bibsource    = {dblp computer science bibliography, https://dblp.org}
}

@article{dantanarayana2025mtp,
  title={MTP: A meaning-typed language abstraction for AI-integrated programming},
  author={Dantanarayana, Jayanaka L and Kang, Yiping and Sivasothynathan, Kugesan and Clarke, Christopher and Li, Baichuan and Kashmira, Savini and Flautner, Krisztian and Tang, Lingjia and Mars, Jason},
  journal={Proceedings of the ACM on Programming Languages},
  volume={9},
  number={OOPSLA2},
  pages={1176--1204},
  year={2025},
  publisher={ACM, New York, NY, USA}
}

@article{beurer2023prompting,
  author       = {Luca Beurer{-}Kellner and
                  Marc Fischer and
                  Martin T. Vechev},
  title        = {Prompting Is Programming: {A} Query Language for Large Language Models},
  journal      = {Proc. {ACM} Program. Lang.},
  volume       = {7},
  number       = {{PLDI}},
  pages        = {1946--1969},
  year         = {2023},
  url          = {https://doi.org/10.1145/3591300},
  doi          = {10.1145/3591300},
  bibsource    = {dblp computer science bibliography, https://dblp.org}
}

@inproceedings{khattab2024dspy,
  author       = {Omar Khattab and
                  Arnav Singhvi and
                  Paridhi Maheshwari and
                  Zhiyuan Zhang and
                  Keshav Santhanam and
                  Sri Vardhamanan and
                  Saiful Haq and
                  Ashutosh Sharma and
                  Thomas T. Joshi and
                  Hanna Moazam and
                  Heather Miller and
                  Matei Zaharia and
                  Christopher Potts},
  title        = {DSPy: Compiling Declarative Language Model Calls into State-of-the-Art
                  Pipelines},
  booktitle    = {The Twelfth International Conference on Learning Representations,
                  {ICLR} 2024, Vienna, Austria, May 7-11, 2024},
  publisher    = {OpenReview.net},
  year         = {2024},
  url          = {https://openreview.net/forum?id=sY5N0zY5Od},
  bibsource    = {dblp computer science bibliography, https://dblp.org}
}

@article{sharma2025promptpex,
  author       = {Reshabh K. Sharma and
                  Jonathan de Halleux and
                  Shraddha Barke and
                  Ben Zorn},
  title        = {PromptPex: Automatic Test Generation for Language Model Prompts},
  journal      = {CoRR},
  volume       = {abs/2503.05070},
  year         = {2025},
  url          = {https://doi.org/10.48550/arXiv.2503.05070},
  doi          = {10.48550/ARXIV.2503.05070},
  eprinttype   = {arXiv},
  eprint       = {2503.05070},
  bibsource    = {dblp computer science bibliography, https://dblp.org}
}

@article{hamidi2026effective,
  author       = {Asma Hamidi and
                  Michael Konstantinou and
                  Renzo Degiovanni and
                  Mike Papadakis},
  title        = {How effective are traditional test criteria at detecting bugs in large
                  language models generated code?},
  journal      = {CoRR},
  volume       = {abs/2609.09315},
  year         = {2026},
  url          = {https://doi.org/10.48550/arXiv.2609.09315},
  doi          = {10.48550/ARXIV.2609.09315},
  eprinttype   = {arXiv},
  eprint       = {2609.09315},
  bibsource    = {dblp computer science bibliography, https://dblp.org}
}

@inproceedings{hamidi2025intent,
  author       = {Asma Hamidi and
                  Ahmed Khanfir and
                  Mike Papadakis},
  title        = {Intent-Based Mutation Testing: From Naturally Written Programming
                  Intents to Mutants},
  booktitle    = {{IEEE} International Conference on Software Testing, Verification
                  and Validation, {ICST} 2025 - Workshops, Naples, Italy, March 31 -
                  April 4, 2025},
  pages        = {347--357},
  publisher    = {{IEEE}},
  year         = {2025},
  url          = {https://doi.org/10.1109/ICSTW64639.2025.10962508},
  doi          = {10.1109/ICSTW64639.2025.10962508},
  bibsource    = {dblp computer science bibliography, https://dblp.org}
}

@inproceedings{jacovi2020towards,
  author       = {Alon Jacovi and
                  Yoav Goldberg},
  editor       = {Dan Jurafsky and
                  Joyce Chai and
                  Natalie Schluter and
                  Joel R. Tetreault},
  title        = {Towards Faithfully Interpretable {NLP} Systems: How Should We Define
                  and Evaluate Faithfulness?},
  booktitle    = {Proceedings of the 58th Annual Meeting of the Association for Computational
                  Linguistics, {ACL} 2020, Online, July 5-10, 2020},
  pages        = {4198--4205},
  publisher    = {Association for Computational Linguistics},
  year         = {2020},
  url          = {https://doi.org/10.18653/v1/2020.acl-main.386},
  doi          = {10.18653/V1/2020.ACL-MAIN.386},
  bibsource    = {dblp computer science bibliography, https://dblp.org}
}

@inproceedings{turpin2023language,
  author       = {Miles Turpin and
                  Julian Michael and
                  Ethan Perez and
                  Samuel R. Bowman},
  editor       = {Alice Oh and
                  Tristan Naumann and
                  Amir Globerson and
                  Kate Saenko and
                  Moritz Hardt and
                  Sergey Levine},
  title        = {Language Models Don't Always Say What They Think: Unfaithful Explanations
                  in Chain-of-Thought Prompting},
  booktitle    = {Advances in Neural Information Processing Systems 36: Annual Conference
                  on Neural Information Processing Systems 2023, NeurIPS 2023, New Orleans,
                  LA, USA, December 10 - 16, 2023},
  year         = {2023},
  url          = {http://papers.nips.cc/paper\_files/paper/2023/hash/ed3fea9033a80fea1376299fa7863f4a-Abstract-Conference.html},
  bibsource    = {dblp computer science bibliography, https://dblp.org}
}

@inproceedings{li2020debug,
  author       = {Yuanbo Li and
                  Shuo Ding and
                  Qirun Zhang and
                  Davide Italiano},
  editor       = {Alastair F. Donaldson and
                  Emina Torlak},
  title        = {Debug information validation for optimized code},
  booktitle    = {Proceedings of the 41st {ACM} {SIGPLAN} International Conference on
                  Programming Language Design and Implementation, {PLDI} 2020, London,
                  UK, June 15-20, 2020},
  pages        = {1052--1065},
  publisher    = {{ACM}},
  year         = {2020},
  url          = {https://doi.org/10.1145/3385412.3386020},
  doi          = {10.1145/3385412.3386020},
  bibsource    = {dblp computer science bibliography, https://dblp.org}
}

@inproceedings{diluna2021debug2,
  author       = {Giuseppe Antonio Di Luna and
                  Davide Italiano and
                  Luca Massarelli and
                  Sebastian {\"{O}}sterlund and
                  Cristiano Giuffrida and
                  Leonardo Querzoni},
  editor       = {Tim Sherwood and
                  Emery D. Berger and
                  Christos Kozyrakis},
  title        = {Who's debugging the debuggers? exposing debug information bugs in
                  optimized binaries},
  booktitle    = {{ASPLOS} '21: 26th {ACM} International Conference on Architectural
                  Support for Programming Languages and Operating Systems, Virtual Event,
                  USA, April 19-23, 2021},
  pages        = {1034--1045},
  publisher    = {{ACM}},
  year         = {2021},
  url          = {https://doi.org/10.1145/3445814.3446695},
  doi          = {10.1145/3445814.3446695},
  bibsource    = {dblp computer science bibliography, https://dblp.org}
}

@inproceedings{yang2019automatic,
  author       = {Yibiao Yang and
                  Yanyan Jiang and
                  Zhiqiang Zuo and
                  Yang Wang and
                  Hao Sun and
                  Hongmin Lu and
                  Yuming Zhou and
                  Baowen Xu},
  title        = {Automatic Self-Validation for Code Coverage Profilers},
  booktitle    = {34th {IEEE/ACM} International Conference on Automated Software Engineering,
                  {ASE} 2019, San Diego, CA, USA, November 11-15, 2019},
  pages        = {79--90},
  publisher    = {{IEEE}},
  year         = {2019},
  url          = {https://doi.org/10.1109/ASE.2019.00018},
  doi          = {10.1109/ASE.2019.00018},
  bibsource    = {dblp computer science bibliography, https://dblp.org}
}

@inproceedings{yang2023heterogeneous,
  author       = {Yibiao Yang and
                  Maolin Sun and
                  Yang Wang and
                  Qingyang Li and
                  Ming Wen and
                  Yuming Zhou},
  editor       = {Satish Chandra and
                  Kelly Blincoe and
                  Paolo Tonella},
  title        = {Heterogeneous Testing for Coverage Profilers Empowered with Debugging
                  Support},
  booktitle    = {Proceedings of the 31st {ACM} Joint European Software Engineering
                  Conference and Symposium on the Foundations of Software Engineering,
                  {ESEC/FSE} 2023, San Francisco, CA, USA, December 3-9, 2023},
  pages        = {670--681},
  publisher    = {{ACM}},
  year         = {2023},
  url          = {https://doi.org/10.1145/3611643.3616340},
  doi          = {10.1145/3611643.3616340},
  bibsource    = {dblp computer science bibliography, https://dblp.org}
}

@inproceedings{zhang2025debcovdiff,
  author       = {Wentao Zhang and
                  Jinghao Jia and
                  Erkai Yu and
                  Darko Marinov and
                  Tianyin Xu},
  title        = {DebCovDiff: Differential Testing of Coverage Measurement Tools on
                  Real-World Projects},
  booktitle    = {40th {IEEE/ACM} International Conference on Automated Software Engineering,
                  {ASE} 2025, Seoul, Korea, Republic of, November 16-20, 2025},
  pages        = {1083--1094},
  publisher    = {{IEEE}},
  year         = {2025},
  url          = {https://doi.org/10.1109/ASE63991.2025.00094},
  doi          = {10.1109/ASE63991.2025.00094},
  bibsource    = {dblp computer science bibliography, https://dblp.org}
}

@article{velasco2026automated,
  author       = {Alejandro Velasco and
                  Nathan Wintersgill and
                  Trevor Stalnaker and
                  Oscar Chaparro and
                  Denys Poshyvanyk},
  title        = {On Automated and Explainable Provenance of AI-Generated Code},
  journal      = {CoRR},
  volume       = {abs/2608.02329},
  year         = {2026},
  url          = {https://doi.org/10.48550/arXiv.2608.02329},
  doi          = {10.48550/ARXIV.2608.02329},
  eprinttype   = {arXiv},
  eprint       = {2608.02329},
  bibsource    = {dblp computer science bibliography, https://dblp.org}
}

@article{jia2010analysis,
  author       = {Yue Jia and
                  Mark Harman},
  title        = {An Analysis and Survey of the Development of Mutation Testing},
  journal      = {{IEEE} Trans. Software Eng.},
  volume       = {37},
  number       = {5},
  pages        = {649--678},
  year         = {2011},
  url          = {https://doi.org/10.1109/TSE.2010.62},
  doi          = {10.1109/TSE.2010.62},
  bibsource    = {dblp computer science bibliography, https://dblp.org}
}

@article{abreu2007accuracy,
  author       = {Rui Abreu and
                  Peter Zoeteweij and
                  Rob Golsteijn and
                  Arjan J. C. van Gemund},
  title        = {A practical evaluation of spectrum-based fault localization},
  journal      = {J. Syst. Softw.},
  volume       = {82},
  number       = {11},
  pages        = {1780--1792},
  year         = {2009},
  url          = {https://doi.org/10.1016/j.jss.2009.06.035},
  doi          = {10.1016/J.JSS.2009.06.035},
  bibsource    = {dblp computer science bibliography, https://dblp.org}
}

@article{piskala2026spec,
  author       = {Deepak Babu Piskala},
  title        = {Spec-Driven Development:From Code to Contract in the Age of {AI} Coding
                  Assistants},
  journal      = {CoRR},
  volume       = {abs/2602.00180},
  year         = {2026},
  url          = {https://doi.org/10.48550/arXiv.2602.00180},
  doi          = {10.48550/ARXIV.2602.00180},
  eprinttype   = {arXiv},
  eprint       = {2602.00180},
  bibsource    = {dblp computer science bibliography, https://dblp.org}
}

@article{monperrus2026bootstrapping,
  author       = {Martin Monperrus},
  title        = {Bootstrapping Coding Agents: The Specification Is the Program},
  journal      = {{IEEE} Softw.},
  volume       = {43},
  number       = {4},
  pages        = {19--22},
  year         = {2026},
  url          = {https://doi.org/10.1109/MS.2026.3687051},
  doi          = {10.1109/MS.2026.3687051},
  bibsource    = {dblp computer science bibliography, https://dblp.org}
}

@article{hassan2026towards,
  author       = {Ahmed E. Hassan and
                  Gustavo Ansaldi Oliva and
                  Dayi Lin and
                  Boyuan Chen and
                  Zhen Ming (Jack) Jiang},
  title        = {Towards AI-Native Software Engineering {(SE} 3.0): {A} Vision and
                  a Challenge Roadmap},
  journal      = {{ACM} Trans. Softw. Eng. Methodol.},
  volume       = {35},
  number       = {9},
  pages        = {268:1--268:25},
  year         = {2026},
  url          = {https://doi.org/10.1145/3807901},
  doi          = {10.1145/3807901},
  bibsource    = {dblp computer science bibliography, https://dblp.org}
}

@inproceedings{renieres2003fault,
  author       = {Manos Renieris and
                  Steven P. Reiss},
  title        = {Fault Localization With Nearest Neighbor Queries},
  booktitle    = {18th {IEEE} International Conference on Automated Software Engineering
                  {(ASE} 2003), 6-10 October 2003, Montreal, Canada},
  pages        = {30--39},
  publisher    = {{IEEE} Computer Society},
  year         = {2003},
  url          = {https://doi.org/10.1109/ASE.2003.1240292},
  doi          = {10.1109/ASE.2003.1240292},
  bibsource    = {dblp computer science bibliography, https://dblp.org}
}

@article{larbi2026prompts,
  author       = {Maya Larbi and
                  Amal Akli and
                  Mike Papadakis and
                  Rihab Bouyousfi and
                  Maxime Cordy and
                  Federica Sarro and
                  Yves Le Traon},
  title        = {When Prompts Go Wrong: Evaluating Code Model Robustness to Ambiguous,
                  Contradictory, and Incomplete Task Descriptions},
  journal      = {CoRR},
  volume       = {abs/2507.20439},
  year         = {2025},
  url          = {https://doi.org/10.48550/arXiv.2507.20439},
  doi          = {10.48550/ARXIV.2507.20439},
  eprinttype   = {arXiv},
  eprint       = {2507.20439},
  bibsource    = {dblp computer science bibliography, https://dblp.org}
}

@article{rojas2017whole,
  author       = {Jos{\'{e}} Miguel Rojas and
                  Mattia Vivanti and
                  Andrea Arcuri and
                  Gordon Fraser},
  title        = {A detailed investigation of the effectiveness of whole test suite
                  generation},
  journal      = {Empir. Softw. Eng.},
  volume       = {22},
  number       = {2},
  pages        = {852--893},
  year         = {2017},
  url          = {https://doi.org/10.1007/s10664-015-9424-2},
  doi          = {10.1007/S10664-015-9424-2},
  bibsource    = {dblp computer science bibliography, https://dblp.org}
}

@inproceedings{abdullin2025testwars,
  author       = {Azat Abdullin and
                  Pouria Derakhshanfar and
                  Annibale Panichella},
  title        = {Test Wars: {A} Comparative Study of SBST, Symbolic Execution, and
                  LLM-Based Approaches to Unit Test Generation},
  booktitle    = {{IEEE} Conference on Software Testing, Verification and Validation,
                  {ICST} 2025, Napoli, Italy, March 31 - April 4, 2025},
  pages        = {221--232},
  publisher    = {{IEEE}},
  year         = {2025},
  url          = {https://doi.org/10.1109/ICST62969.2025.10989033},
  doi          = {10.1109/ICST62969.2025.10989033},
  bibsource    = {dblp computer science bibliography, https://dblp.org}
}

@article{ge2025tracing,
  author       = {Chuyan Ge and
                  Tiantian Wang and
                  Xiaotian Yang and
                  Christoph Treude},
  title        = {Cross-Level Requirements Tracing Based on Large Language Models},
  journal      = {{IEEE} Trans. Software Eng.},
  volume       = {51},
  number       = {7},
  pages        = {2044--2066},
  year         = {2025},
  url          = {https://doi.org/10.1109/TSE.2025.3572094},
  doi          = {10.1109/TSE.2025.3572094},
  bibsource    = {dblp computer science bibliography, https://dblp.org}
}

\end{document}